\documentclass{article}
\usepackage[margin=2cm]{geometry}
\usepackage[utf8]{inputenc} % allow utf-8 input
\usepackage[T1]{fontenc}    % use 8-bit T1 fonts
\usepackage{hyperref}       % hyperlinks
\usepackage{url}            % simple URL typesetting
\usepackage{booktabs}       % professional-quality tables
\usepackage{amsfonts}       % blackboard math symbols
\usepackage{nicefrac}       % compact symbols for 1/2, etc.
\usepackage{microtype}      % microtypography
\usepackage{graphicx}
\graphicspath{{Figures/}}
\usepackage{array}
\usepackage{amssymb, amsmath, amsthm}
\usepackage{graphicx}
\usepackage{lmodern,url}
\usepackage{cite}
\usepackage{makecell} % Sirve para hacer doble línea en una celda de tabla
\usepackage{cancel}
\usepackage{multirow}
\usepackage{microtype}
\usepackage{lineno}
\usepackage{lscape}
\usepackage{xspace}
\usepackage{xcolor}
\usepackage{siunitx}
\usepackage{todonotes}
\usepackage{booktabs}
\usepackage[ruled,vlined]{algorithm2e}
\usepackage{optidef}
\usepackage{mathdots}
\usepackage{subcaption}
\usepackage{csquotes}
\usepackage{caption}
\usepackage{verbatim}
\usepackage{ulem}
\DeclareMathOperator{\Var}{\text{Var}}

\newcommand{\figref}[1]{Fig.~\ref{#1}}

\usepackage{amsmath}
\usepackage{tikz}
\usetikzlibrary{fit}
\usetikzlibrary{positioning}
\tikzset{%
  highlight/.style={rectangle,rounded corners,fill=red!15,draw,fill opacity=0.25,thick,inner sep=0pt}
}

\definecolor{mygreen}{RGB}{160, 242,182}%160, 242, 182

\definecolor{mypurple}{RGB}{236, 223, 234}

\newcommand{\E}{\mathbb{E}}
\newcommand{\ncohort}{\ensuremath{n}\xspace}
\newcommand{\neff}{\ensuremath{n_{\rm eff}}\xspace}
\newcommand{\npat}{\ensuremath{n_{\rm pat}}\xspace}
\newcommand{\nbatches}{\ensuremath{n_{\rm sim}}\xspace}
\newcommand{\nrandom}{\ensuremath{n_{\rm rand}}\xspace}
\newcommand{\seasAmpl}{\ensuremath{a_{\rm s}}\xspace}
\newcommand{\seasPhase}{\ensuremath{\phi_0}\xspace}
\newcommand{\testAccuracy}{\ensuremath{s}\xspace}
\newcommand{\propCR}{\ensuremath{p}\xspace}
\newcommand{\probContact}{\ensuremath{c_{\rm pop}}\xspace}
\newcommand{\probHouse}{\ensuremath{c_{\rm house}}\xspace}
\newcommand{\nInflux}{\ensuremath{N_{\rm influx}}\xspace}

\newcommand{\init}{\ensuremath{I_{0}}\xspace}
\newcommand{\rcorr}{\ensuremath{r_{\rm pearson}}\xspace}
\newcommand{\smape}{\ensuremath{e_{\rm season}}\xspace}
\newcommand{\epeak}{\ensuremath{e_{\rm peak}}\xspace}
\newcommand{\pComp}{\ensuremath{c}\xspace}

\allowdisplaybreaks
\title{Factors shaping epidemic observability in cohort-based surveillance with self-testing and digital reporting}

\usepackage{authblk}

\author[1,8$\dagger$*]{Robyn J. N. Kettlitz}
\author[2$\dagger$]{Fanshu Fang}
\author[3]{Anamaría Daza-Sanchez}
\author[4,5]{Janik Suer}
\author[6]{David Medina-Ortiz}
\author[2]{Zhongliang Zhao}
\author[1,8]{Stefanie Castell}
\author[4,5]{André Karch}
\author[4,5]{Veronika K. Jaeger}
\author[3]{Alvaro Olivera-Nappa}
\author[7*]{Karen Y. Oróstica}
\author[2,5*]{Seba Contreras}

\affil[1]{Department of Epidemiology, Helmholtz Centre for Infection Research, Brunswick, Lower Saxony, Germany.}
\affil[2]{Hangzhou International Innovation Institute, Beihang University, Hangzhou, China.}
\affil[3] {Centre for Biotechnology and Bioengineering - CeBiB, Department of Chemical Engineering, Biotechnology and Materials - DIQBM, University of Chile, Santiago, Chile}
\affil[4]{Institute of Epidemiology and Social Medicine, University of Münster, Münster, Germany}
\affil[5]{Interdisciplinary Center for the Mathematical Modeling of Infectious Disease Dynamics (IMMIDD), University of Münster, Münster, Germany.}
\affil[6]{Departamento de Ingeniería en Computación, Universidad de Magallanes, Punta Arenas, Chile}
\affil[7]{Institute of Data Science, Universidad del Desarrollo, Santiago, Chile}
\affil[8]{PCR-4-ALL study group member}

\affil[ ]{* Corresponding Author(s): Seba Contreras (contreras@buaa.edu.cn), Robyn J. N. Kettlitz (robynkettlitz@gmail.com), Karen Y. Oróstica (korostica09@gmail.com)}
\affil[ ]{{$\dagger$} These authors contributed equally}

\date{\today}

\begin{document}
%TC:ignore
\maketitle
\vspace*{-1cm}
\begin{abstract}
Cohort-based surveillance of respiratory infections with self-testing and digital symptom reporting offers a promising complement to sentinel programs, which are prone to selection bias. Yet how accurately and precisely such cohorts estimate incidence, and how design affects their performance, remain unclear. We develop a dual-layer framework that separates epidemic dynamics from their observation and accounts for stochasticity in both processes. We compare weekly, symptom-triggered, and mixed self-testing (symptom-triggered plus random weekly tests) under imperfect compliance with testing, time-varying test sensitivity, and co-circulation of a test-evasive pathogen. On average, estimated incidence captures only a fraction $\theta$ of true incidence. This fraction depends on testing protocol, compliance, test sensitivity, and the asymptomatic fraction, but not on cohort size. The calibrated estimate (divided by $\theta$) is as precise as that from a fully observed cohort with effective size \neff, which is at most $\theta$ times the actual cohort size. If $\theta$ is known and infection-to-detection delays are corrected, this estimate is unbiased, and its confidence intervals have near-nominal coverage. After calibration, a larger mixed-testing cohort can be as precise as a smaller weekly-testing cohort, with fewer scheduled tests. Without calibration, mixed testing has lower mean squared error than weekly testing above a cohort-size threshold we derive in closed form. Simulations across 90 agent-based epidemics and a controlled stochastic model, with 100 replicates per design, confirm these results without fitted constants. Overall, calibration corrects observation bias, while larger cohorts reduce only sampling noise.
\end{abstract}

\begin{center}
\end{center}
\clearpage
%TC:endignore

\section{Introduction}

Seasonal respiratory infections, including influenza, respiratory syncytial virus (RSV), and SARS-CoV-2, drive global disease and socioeconomic burden, and the pandemic potential of some sustains the need for continuous monitoring \cite{brett2025collateral,medley2017emerging,contreras2023emergency}. The interplay between pathogen characteristics (e.g., transmissibility and viral interactions) and social behavior challenges surveillance systems, i.e., the infrastructures that collect data on disease dynamics in defined populations \cite{massaro2018resilience}. These infrastructures must keep the epidemic observable across varying epidemiological and operational conditions, so that public health responses can be informed and adaptive \cite{leung2021transmissibility,Perofsky2024Impacts,gomez2021uncertain,Pei2021Optimizing}. Case-based surveillance, whether sentinel or notification-based, rests on acute infections seen in healthcare settings. It is therefore biased toward symptomatic cases, subject to reporting delays, and incompletely representative, which compromises the analysis, interpretation, and generalization of its data
\cite{kumari2026hitchhiker, domenech2026comparison, swaan2018timeliness, gibbons2014underreporting, galanti2020careseeking, bergeri2022seroprevalence, rodiah2023age}. In contrast, cohort studies with self-testing and digital symptom reporting have one advantage: participants' self-tests and symptom reports provide local, individual-level measurements of the epidemic state, capturing infections that sentinel surveillance misses. Collectively, the participants thereby monitor the epidemic in their own population, in the spirit of participatory surveillance.

However, cohort-based surveillance faces financial and logistical challenges, e.g., test supply and digital infrastructure, and sustaining participant engagement and retention \cite{Teague2018Retention,morales2025responsive}. It must also characterize how the study population deviates from the target population over time, and strict statistical representativeness is neither achievable in practice nor required for many questions \cite{rothman2013representativeness, morales2025responsive, heise2022Putting, ortmann2023suitability, rane2026prospective}. These constraints shape cohort size, testing strategies, and their frequency. Cohort surveillance also relies on the reports and test results of individual participants and is thus subject to recall and attrition bias, limited testing compliance, and imperfect test performance \cite{cantarelli2014representativeness}. Despite progress in infectious disease modeling and expert agreement on cohort study design \cite{morales2025responsive}, one question still lacks a quantitative answer: How accurate and precise are the estimates of time-varying infection incidence that a cohort provides, assuming the cohort does not perturb the epidemic? Specifically, we ask how cohort size, participant compliance with testing, test sensitivity, and the rule that triggers a test determine this accuracy and precision.

Measuring such quantities in real-world settings remains difficult, because observational data provide a single realization of two stochastic processes: the spread of the disease and its observation. Simulations can separate the two. The epidemic can be generated once and observed by many independent cohorts, each a sample drawn from the same source population (hereafter a cohort draw). In this setting, both the epidemic and the observation process applied to it are fully known \cite{marshall2015formalizing, tracy2018agent, contreras2023model,mueller2025paradox}. Agent-based models, such as the German Epidemic Microsimulation System (GEMS) \cite{ponge2023evaluating,ponge2024standardized}, further separate the effects of structural design and individual-level stochasticity on the quality of the observation. 

Here, we quantify the accuracy and precision of incidence estimates in cohort-based surveillance and their dependence on the cohort design, accounting for stochasticity in the epidemic and its observation. We separate the two with a dual-layer framework, in which we simulate both a high-resolution ground-truth epidemic and the cohorts and testing protocols that observe it. By construction, the randomness of the spread is then separated from the observation bias (e.g., missed asymptomatic/mild infections and limitations of the testing protocol) and from the sampling noise (i.e., the variation of the estimate across cohort draws and test outcomes). We assume that neither infection nor a test result leads to behavioral changes, a reasonable assumption for mild respiratory infections, so the same ground-truth epidemic can be observed across many cohort draws and protocols. The observation layer can then be analyzed separately, as a weighted sample of a fixed epidemic. We vary cohort size, the self-testing protocol, testing compliance, random-testing probability, the test sensitivity, and the asymptomatic fraction.

Our contributions are fourfold. We show that (i)~Every infection in the cohort enters the estimated incidence with a detection weight $X$, whose first two moments define the detection fraction $\theta=\E[X]$ (the expected ratio of estimated to true incidence) and the effective cohort size $\neff=\ncohort\,\E[X]^2/\E[X^2]$. (ii)~The observation bias $1-\theta$ is the same at every cohort size and sets a lower bound on the error. The precision depends on cohort size, testing compliance, test sensitivity, and the random-testing probability only through \neff. (iii)~After calibration by $\theta$, the estimate is unbiased, and a larger cohort under the mixed protocol is as precise as a smaller one under the periodic protocol, with fewer scheduled tests. Without calibration, the two protocols become equivalent at a cohort size that we derive in closed form, without fitted constants. (iv)~We verify each statement with the GEMS agent-based model and with a controlled stochastic model. Existing cohort studies provide empirical evidence on the feasibility of self-testing for the surveillance of seasonal infections \cite{ortmann2023suitability, rane2026prospective}, and related designs have been analyzed quantitatively (prevalence from repeated probability samples \cite{siems2026case}, incidence under interval-censored periodic testing of individuals \cite{vandormael2018incidence}, and test frequency and sensitivity for transmission control \cite{larremore2021test}). To our knowledge, this is the first quantitative, systematic assessment of the accuracy and precision of the incidence estimates through cohorts with self-testing.

\section{Methods}

\begin{figure}[!h]
    \centering
    \includegraphics[width=160mm]{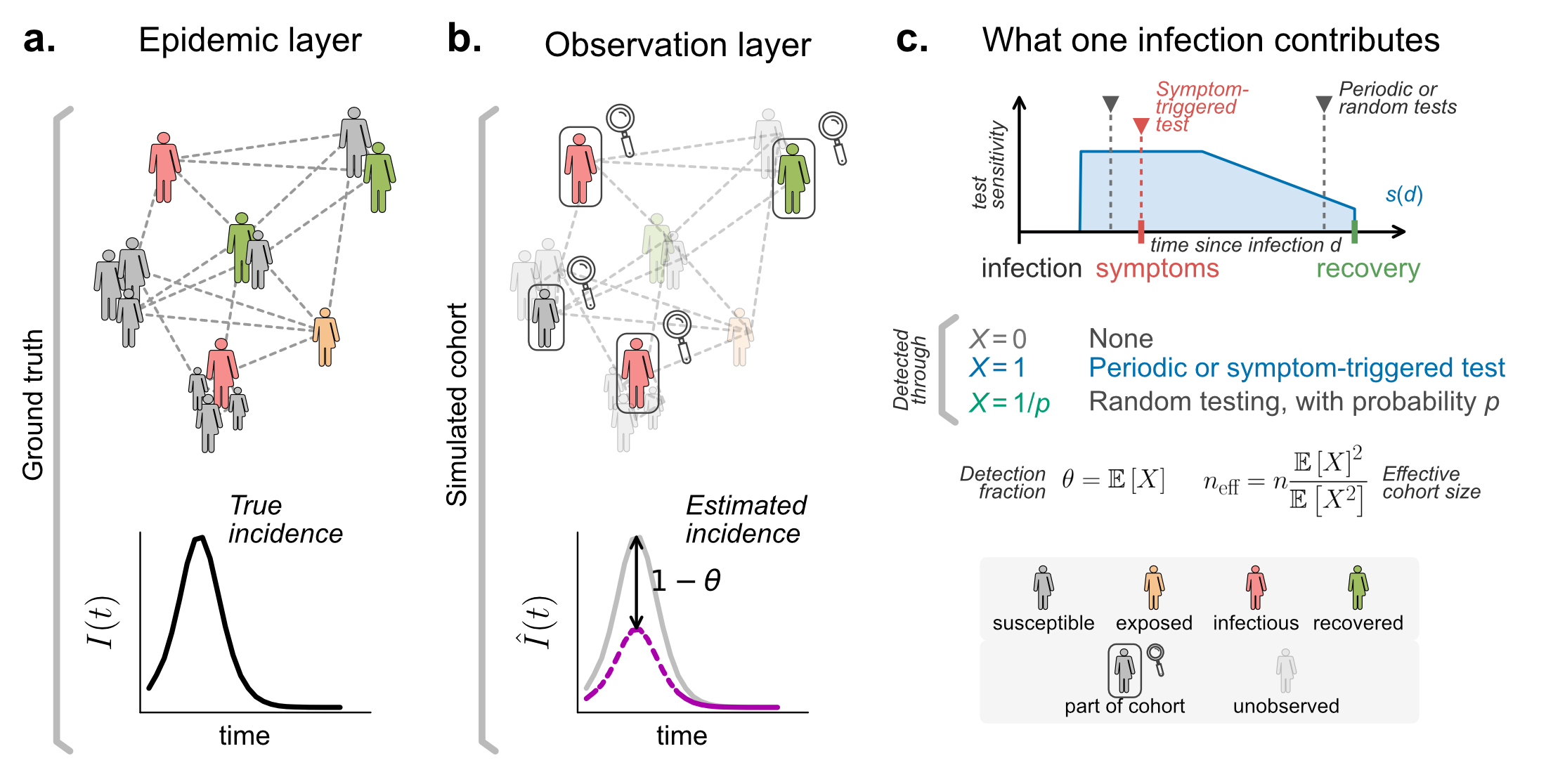}
    \caption{\textbf{The dual-layer framework for cohort surveillance.} \textbf{a.~Epidemic layer.} For a given set of epidemiological parameters, we generate a high-resolution ground-truth incidence curve $I(t)$ (black). \textbf{b.~Observation layer.} Many cohorts of \ncohort participants, each drawn without replacement from the same population, are followed through the same epidemic under a given testing protocol. The estimated curve $\hat{I}(t)$ (dashed purple) fluctuates around $\theta I(t)$, below the truth (gray) by the observation bias $1-\theta$. \textbf{c.~What one infection contributes.} A test detects the infection with the sensitivity $\testAccuracy(d)$, where $d$ is the time since infection (blue). Periodic or random tests (gray triangles) fall on scheduled days, whereas the symptom-triggered test (red triangle) is taken at symptom onset and is absent in asymptomatic infections. The infection contributes a detection weight $X$ to the estimator, and the two moments of $X$ give the detection fraction $\theta$ and the effective cohort size \neff (Section~\ref{secc:channel}).}    
\label{fig:Figure_1}
\end{figure}

We implemented a dual-layer computational framework (\figref{fig:Figure_1}). The epidemic layer generates the ground truth, i.e., individual-level infection trajectories and reference epidemic curves $I(t)$; the observation layer emulates testing protocols on cohorts drawn from that source population and estimates the incidence trajectories $\hat{I}(t)$. We use two epidemic layers under the same estimator and metrics. The first is the agent-based model GEMS \cite{ponge2023evaluating,ponge2024standardized}, which provides ground-truth data with household structure, empirical contact patterns, two co-circulating pathogens, and seasonal forcing; we use it to verify the closed forms in Section~\ref{secc:channel} under realistic conditions. The second is a controlled stochastic model (Section~\ref{secc:models}) in which the epidemic and the cohort draws can be held fixed across a design grid. It allows us to locate the cohort size at which two protocols become equivalent on a fine grid of cohort sizes and designs, to vary the observation parameters one at a time (Supplementary Section~\ref{sup_secc:controlled_maps}), and to confirm the exchange of participants for tests after calibration, including its cost (Supplementary Section~\ref{sup_secc:effort}).

\subsection{Epidemic layer}\label{secc:models}

The agent-based layer was implemented using GEMS v0.7.0. We focused on common respiratory infections with predominantly mild disease courses, e.g., rhinovirus and seasonal coronavirus infections, and the mild episodes that constitute most influenza, RSV, and SARS-CoV-2 infections in adults. Severe diseases lie outside our scope: they lead to behavioral changes or isolation, making it impossible to decouple disease spread from its observation. Newly infected individuals are asymptomatic (i.e., never develop symptoms) with probability $\xi$, and pre-symptomatic otherwise. We varied $\xi$ while keeping all other spreading parameters constant. Two pathogens co-circulate under seasonal forcing: the target pathogen, which the self-test is designed to detect, and a test-evasive pathogen with the same symptomatology and the same $\xi$, which the test cannot detect (Supplementary Section~\ref{sup_secc:abm}). The controlled stochastic model is a chain-binomial SEIR process in a population of $10^6$, with parameters similar to those of the GEMS simulations (Supplementary Section~\ref{sup_secc:ctrl_spec}).

\subsection{Observation layer}\label{secc:stressors}

The observation layer is defined by the cohort size $\ncohort$ (the number of participants; per million population in our simulations, where $N=10^{6}$) and the testing protocol, which determines who is tested and what triggers a test. We evaluated three protocols. In the periodic testing protocol (PTP), cohort members self-test every Monday. In the reactive testing protocol (RTP), testing is triggered by symptom onset. The mixed testing protocol (MTP) combines both: symptomatic individuals test at symptom onset, and on Mondays each week, every cohort member has a probability \propCR of being asked to test; the tested subset is redrawn independently each week. RTP has the lowest testing burden but misses asymptomatic infections, PTP provides systematic coverage independent of symptoms but requires substantially more tests, and MTP interpolates between the two via \propCR, from nearly reactive-only testing ($\propCR\to 0$) to full weekly coverage ($\propCR = 1$).

Three mechanisms make the observation layer imperfect. The first is limited compliance, i.e., participants do not test when required, reflecting testing fatigue, low perceived risk, uncertainty about test use, and access barriers \cite{borek2025acceptability,nguyen2022mixed}. We model it as a memoryless process in which, each week, an individual performs a scheduled test with probability $\pComp$. In the controlled model, compliance also applies to the symptom-triggered test. The second is the dependence of the test's sensitivity on viral load, which we model as a deterministic function $\testAccuracy(d)$ of the time $d$ since infection, zero after recovery. The two models use different profiles (Supplementary Eq.~\ref{eq:Acc_main} and Supplementary Table~\ref{tab:models}). The third mechanism is the test-evasive pathogen, which may lead to symptom-triggered tests; it adds tests without adding detections, so it raises the testing burden (Supplementary Section~\ref{sup_secc:effort}) but not the observation bias. Detections by the random component of MTP are weighted by $1/\propCR$ when estimating incidence, i.e., a Horvitz--Thompson inverse-probability weight \cite{horvitz1952generalization}. Supplementary Section~\ref{sup_secc:obs_rules} gives the detection opportunities of each protocol in the two models.

\subsection{Bias and variance of the incidence estimator}\label{secc:channel}

Here, we define the incidence estimator and state its bias and variance (see Supplementary Section~\ref{sup_secc:derivation} for full derivations). For each random seed, we generate the epidemic once and hold it fixed as ground truth. Thus, all expectations below are taken over the cohort draw and the test outcomes, conditional on the realized weekly incidence $I_w$ of the target pathogen, i.e., the fraction of the population infected in week $w$. A cohort of $\ncohort$ participants is drawn uniformly without replacement from the $N$ individuals of the population. In the controlled model, it is drawn from an effectively infinite population (Supplementary Section~\ref{sup_secc:ctrl_spec}). Each cohort member infected in week $w$ contributes a detection weight $X$ to the estimator. The weight is $X=0$ if no test detected the infection, $X=1$ if a periodic or symptom-triggered test did, and $X=1/\propCR$ if the random-testing component of MTP did. Tests are assumed to have perfect specificity, so participants who are not infected contribute no weight. The estimated incidence is
\begin{equation}\label{eq:estimator}
\hat I_w \;=\; \frac{1}{\ncohort}\sum_{i \in \text{week } w} X_i .
\end{equation}
The sum runs over cohort members infected in week $w$, and each detection is attributed to the week of infection. We assume that the weights of different infections are independent and have the same distribution in every week, with mean $\theta \equiv \E[X]$ (the detection fraction) and second moment $\E[X^2]$.

For $I_w\ll1$ and $\ncohort\ll N$, the estimator has mean and variance
\begin{equation}\label{eq:estimator_moments}
\E[\hat I_w]=\theta\,I_w ,
\qquad
\Var(\hat I_w)\simeq\frac{\E[X^{2}]\,I_w}{\ncohort} .
\end{equation}
We refer to this form as the variance without corrections (see Supplementary Section~\ref{sup_secc:derivation} for the corrections for a finite population and a finite incidence). The first moment of $X$ determines the estimator's accuracy. Its relative bias is $\E[\hat I_w]/I_w-1=-(1-\theta)$. The observation bias $1-\theta$ depends on the protocol, the sensitivity profile, compliance, and $\xi$, not on cohort size. The second moment determines its precision. We call the standard deviation of $\hat I_w$ the sampling noise. It combines two sources of randomness: which participants the draw included and which tests came out positive. The coefficient of variation of $\hat I_w$ is $(\neff I_w)^{-1/2}$, with
\begin{equation}\label{eq:neff}
\neff = \ncohort\,\frac{\E[X]^{2}}{\E[X^{2}]}
\end{equation}
the effective cohort size, i.e., Kish's effective sample size of the weighted sample \cite{kish1965survey}. It is the size of a perfectly observed cohort that would estimate the incidence with the same relative precision. When every detected infection contributes the same amount, $X$ is an indicator, $\E[X^2]=\E[X]$, and $\neff=\ncohort q$ with $q$ the per-infection detection probability. However, the $1/\propCR$ weight in MTP makes $\E[X^2]>\E[X]$, thus \neff is strictly smaller than $\ncohort q$ (Table~\ref{tab:variables} summarizes the notation).

When $\theta$ is known, the calibrated estimator $\tilde I_w=\hat I_w/\theta$ is unbiased, with variance $\Var(\hat I_w)/\theta^{2}$. Calibration therefore leaves the coefficient of variation unchanged: \neff determines the precision of both estimators, and $\theta$ only the accuracy of the uncalibrated one. We build the confidence interval from the cohort itself, as the gamma interval of Fay and Feuer for a weighted sum of Poisson counts \cite{fay1997confidence}, which keeps a positive upper bound in a week without detections (Supplementary Section~\ref{sup_secc:derivation}). All coverages reported below refer to it. Importantly, the interval does not include the uncertainty of $\theta$ itself, which adds a component to the relative variance that cohort size does not reduce (Supplementary Section~\ref{sup_secc:derivation}). We treat $\theta$ as known throughout and use the value measured on all infections of the same epidemic.

Attributing each detection to the week of infection is possible in both models, where the day of infection of every detected participant is known. A cohort that reports in real time knows only the day of the test and must re-date its detections before calibration (Supplementary Section~\ref{sup_secc:weekly}).

The three protocols lead to different moments of $X$ (Supplementary Section~\ref{sup_secc:derivation}). Under PTP, $\E[X]=\E[X^2]=\pComp\,q_{\mathrm{PTP}}$, with $q_{\mathrm{PTP}}$ the detection probability at full compliance. Under RTP, $\E[X]=\E[X^2]=(1-\xi)\,s_{\mathrm{RTP}}$, with $s_{\mathrm{RTP}}$ the sensitivity of the symptom-triggered test (0.90 in the agent-based model). Under MTP at full compliance, $\E[X]=a+b$ and $\E[X^2]=a+b/\propCR$, where $a$ is the probability that the symptom-triggered test succeeds and $b\propCR$ the probability that it fails and the random test succeeds. Below full compliance, $b$ carries a factor \pComp. These forms hold under the agent-based rules, in which the symptom-triggered test is evaluated first. There, the weight $1/\propCR$ cancels the probability \propCR in the mean: increasing the random-testing probability changes the estimate's sampling noise and leaves its expectation unchanged. In the controlled model, a random test can precede the symptom-triggered one. An infection whose symptoms would have been revealed can then enter with the weight $1/\propCR$. Both moments of MTP therefore depend on \propCR, and we compute them for each design cell, i.e., for each combination of the design parameters (Supplementary Section~\ref{sup_secc:ctrl_spec}).

\subsection{Accuracy and precision metrics of the incidence estimate}\label{secc:metrics}

We evaluate the estimator over $R$ replicates of the observation of one fixed epidemic, i.e., over cohort draws and test outcomes. For each week $w$, we compute the bias $b_w$ and the variance $s_w^{2}$ of the estimate over the replicates, and the mean squared error $\mathrm{MSE}_w$, i.e., the mean of $(\hat I_w-I_w)^{2}$ over the replicates (Supplementary Eq.~\ref{eq:bias_var}). We summarize them over the weeks of the season $\mathcal{S}$, i.e., the contiguous run of weeks around the peak in which $I_w$ exceeds $5\%$ of its maximum, as the relative bias $B$ and the relative root mean squared error (RMSE),
\begin{equation}\label{eq:rbias_rrmse}
B=\frac{\sum_{w\in\mathcal{S}}b_w}{\sum_{w\in\mathcal{S}}I_w},
\qquad
\mathrm{rRMSE}=\sqrt{\frac{\sum_{w\in\mathcal{S}}\mathrm{MSE}_w}{\sum_{w\in\mathcal{S}}I_w^{2}}} .
\end{equation}
Equation~\ref{eq:estimator_moments} predicts both. In expectation, $B=-(1-\theta)$ and
\begin{equation}\label{eq:mse_decomposition}
\mathrm{rRMSE}^{2}\;\simeq\;(1-\theta)^{2}\;+\;\frac{\E[X^{2}]}{\ncohort}\,\frac{\sum_{w\in\mathcal{S}}I_w}{\sum_{w\in\mathcal{S}}I_w^{2}} ,
\end{equation}
i.e., the squared observation bias plus a sampling term that decreases as $1/\ncohort$. For the calibrated estimator, the first term vanishes and the second becomes $\neff^{-1}\sum_{w}I_w/\sum_{w}I_w^{2}$. For the confidence intervals, we report the empirical coverage, defined as the fraction of replicates and weeks of the season in which the interval contains $I_w$. The accuracy of the incidence estimate refers to its bias, and its precision to its variance. For the diagnostic test, we write test sensitivity and test specificity (test accuracy in some fields).

In addition, we compare the ground-truth incidence $I_w$ with a single estimate $\hat{I}_w$ through three descriptive statistics, computed over the weeks of the season (Supplementary Section~\ref{sup_secc:metrics_si}). The Pearson correlation \rcorr measures the agreement in temporal pattern, i.e., how well the estimate follows the rise and fall of the epidemic. The symmetric mean absolute percentage error (hereafter the seasonal error, \smape) and the relative error at the peak of the true curve (hereafter the peak error, \epeak) measure the error in magnitude over the season and at its peak, in percent. The correlation is invariant to the scale of $\hat I_w$ and is therefore insensitive to the observation bias. We thus use it only to describe the temporal pattern, not as a measure of accuracy.

The two moments of $X$ also determine the three descriptive statistics (derivations in Supplementary Section~\ref{sup_secc:derivation}). Three consequences follow. First, the Pearson correlation is unchanged by the factor $\theta$, so
\begin{equation}\label{eq:collapse}
\rcorr=\frac{r_{\infty}}{\sqrt{1+\kappa/\neff}},
\qquad \kappa=\frac{\overline{I}}{\Var(I)}\ \text{over the weeks of the season},
\end{equation}
where $r_{\infty}$, the correlation when $\ncohort\to\infty$, and $\kappa$, the mean-to-variance ratio of the true weekly curve, depend only on the epidemic, and \neff on the observation layer. Since each detection is attributed to the week of infection, $r_\infty=1$, so that Eq.~\ref{eq:collapse} contains no fitted constant and $1/\rcorr^{2}-1=\kappa/\neff$ is proportional to the squared relative RMSE of the calibrated estimator (Eq.~\ref{eq:mse_decomposition}). Thus, for the precision of the estimate and the Pearson correlation, cohort size, compliance, sensitivity, and the random-testing probability (in MTP) constitute a single design variable (\neff) rather than four. Second, as $\ncohort\to\infty$, $\hat I_w\to\theta I_w$ and the two errors converge to values set by the observation bias alone,
\begin{equation}\label{eq:floors}
\epeak\;\longrightarrow\;100\,\lvert 1-\theta\rvert ,
\qquad
\smape\;\longrightarrow\;200\,\frac{\lvert 1-\theta\rvert}{1+\theta},
\end{equation}
which cohort size cannot reduce; we refer to them as the lower bounds that the observation bias sets on the mean error. For the peak error, the bound holds at every cohort size when $\theta$ is evaluated at the peak week, since $\E\lvert\hat I_w-I_w\rvert\geq\lvert\E[\hat I_w]-I_w\rvert$. Third, the two errors compare $\hat I_w$ with a fixed ground truth, so their sampling noise is the standard deviation of $\hat I_w$ itself, $\sqrt{\E[X^2] I_w/\ncohort}$, which depends on $\E[X^2]$ and not on $\theta$. Two protocols observing the same epidemic therefore differ only in $\theta$ and $\E[X^2]$. For PTP (P) and MTP (M), equating Eq.~\ref{eq:mse_decomposition} for the two protocols gives the cohort size at which their mean squared errors are equal, the equivalence cohort size, without a fitted constant:
\begin{equation}\label{eq:nstar_mse}
n^{*}_{\mathrm{MSE}}=\frac{\E[X^{2}]_{P}-\E[X^{2}]_{M}}{(1-\theta_{M})^{2}-(1-\theta_{P})^{2}}\;\frac{\sum_{w\in\mathcal{S}}I_w}{\sum_{w\in\mathcal{S}}I_w^{2}}.
\end{equation}
The moments follow from the protocol, and the ratio of the two sums follows from the epidemic. Below $n^*$, the protocol with the smaller sampling noise has the smaller error, and, above it, the protocol with the smaller observation bias. For the seasonal and the peak error, the equivalence cohort size is measured from the crossing of the error curves (Supplementary Section~\ref{sup_secc:equivalence}).

\subsection{Simulation experiments}\label{secc:setting}

Table~\ref{tab:parameters} lists the design parameters of the observation layer, and Supplementary Tables~\ref{tab:gems} and~\ref{tab:SI_stoch_params} give the parameters of the two epidemic layers and the simulation ensemble. For the agent-based experiments, we generate $\nbatches=10$ random populations of $N=\num{1000000}$ individuals with the GEMS automatic builder. For each population, we simulate epidemics of the two co-circulating pathogens over one year, varying $\xi$ from $0.1$ to $0.9$, i.e., 90 epidemics in total (Supplementary Table~\ref{tab:gems}). We vary the cohort size \ncohort from 100 to \num{100000} participants (0.01\% to 10\% of the population), as in real-world studies from regional infection cohorts to large population-based ones \cite{ortmann2023suitability, morales2025responsive}, together with the compliance \pComp under PTP and the random-testing probability \propCR under MTP (Supplementary Section~\ref{sup_secc:abm} lists the grids). For each epidemic and cohort size, we draw 50 cohorts and simulate each test outcome twice, i.e., $R=100$ replicates of the observation. The same cohort draws are used for all protocols and all design values, so that two designs differ only in the observation layer.

In the controlled model, we generate the epidemic ensemble (8 realizations) once and reuse it at every point on the design grid, with $R=100$ replicates each and 60 log-spaced cohort sizes from 300 to $10^5$. Around the baseline $\xi=0.5$, $\propCR=0.25$, $\pComp=1$, we vary $\xi$ and \propCR jointly on a $21\times21$ grid at $\pComp=1$ and $0.5$, and \pComp, the importation, $s_{\max}$ and \propCR one at a time (Supplementary Sections~\ref{sup_secc:controlled_maps} and~\ref{sup_secc:ctrl_spec}). The measured equivalence cohort size is the cohort size at which the error curves of two protocols first cross.

\begin{table*}[ht!]\caption{\textbf{Design parameters of the observation layer.} Ranges explored in the agent-based experiments; the parameters of the epidemic layer and of the simulation ensemble are listed in Supplementary Table~\ref{tab:gems}; those of the controlled model are listed in Supplementary Table~\ref{tab:SI_stoch_params}.}
\label{tab:parameters}
\centering
\begin{tabular}{lp{8cm}ll}\toprule
Parameter       & Definition   & Range explored & Units \\\midrule
$\ncohort$      & Cohort size (participants per million population, since $N=10^{6}$)       & 0.01 -- 10\% of $N$ (100 -- \num{100000}) & people      \\
$\pComp$    & Probability of compliance with scheduled tests (PTP and MTP) & 1--100\%  &  -- \\
$\propCR$    & Probability of a random-testing request per week (MTP)                   & 1.9--100\%  &  -- \\
$\xi$           & Fraction of asymptomatic infections                      & 10--90\%  & -- \\
$\testAccuracy$ & Test sensitivity                               & 0--95\%      & -- \\
\bottomrule
\end{tabular}%
\end{table*}

\begin{table*}[ht!]
\caption{\textbf{Variables of the two layers and the quantities that describe the observation.}}
\label{tab:variables}
\centering
\begin{tabular}{lp{7.2cm}ll}\toprule
Symbol       & Definition   & Formula & Units \\\midrule
$I_w$           & Ground-truth incidence in week $w$ & Infections/$N$ & -- \\
$\hat{I}_w$     & Estimated incidence in week $w$   & Eq.~\ref{eq:estimator} & -- \\
$\tilde{I}_w$   & Calibrated estimate of the incidence in week $w$ & $\hat I_w/\theta$ & -- \\
$d$             & Infection-to-testing interval & $d = t_{\rm test} - t_{\rm infection}$ & days \\
$\testAccuracy(d)$ & Time-dependent test sensitivity & Supplementary Eqs.~\ref{eq:Acc_main} and~\ref{eq:Acc_SI} & -- \\
$X$ & Detection weight of one infection & $0$, $1$, or $1/\propCR$ (Section~\ref{secc:channel}) & -- \\
$\theta$ & Detection fraction; $1-\theta$ is the observation bias & $\E[X]$ & -- \\
\neff & Effective cohort size; the relative sampling noise of $\hat I_w$ is $(\neff I_w)^{-1/2}$ & Eq.~\ref{eq:neff} & people \\
$q_{\mathrm{PTP}}$, $a$, $b$ & Protocol constants: detection probability of PTP at full compliance; success probability of the symptom-triggered component of MTP; random-testing constant of MTP & Section~\ref{secc:channel}, Supplementary Table~\ref{tab:constants} & -- \\
$\kappa$ & Constant of the epidemic: mean-to-variance ratio of $I_w$ over the season & Eq.~\ref{eq:collapse} & -- \\
$n^*$ & Equivalence cohort size of PTP and MTP & Eq.~\ref{eq:nstar_mse} & people \\
$B$, rRMSE & Relative bias and relative root mean squared error of the estimator over the season & Eq.~\ref{eq:rbias_rrmse} & -- \\
\rcorr & Correlation (agreement in temporal pattern) &      Supplementary Eq.~\ref{eq:r_pearson}  &   -- \\
\smape & Seasonal error (magnitude, whole season) &       Supplementary Eq.~\ref{eq:e_season}  &  \% \\
\epeak  & Peak error (magnitude, at the peak week) &       Supplementary Eq.~\ref{eq:e_season} &   \% \\
\bottomrule
\end{tabular}%
\end{table*}

\clearpage
\section{Results}\label{secc:results}

\subsection{Larger cohorts reduce the sampling noise but leave the observation bias unchanged}\label{secc:results_protocols}

\begin{figure}[!h]
    \centering
    \includegraphics[width=180mm]{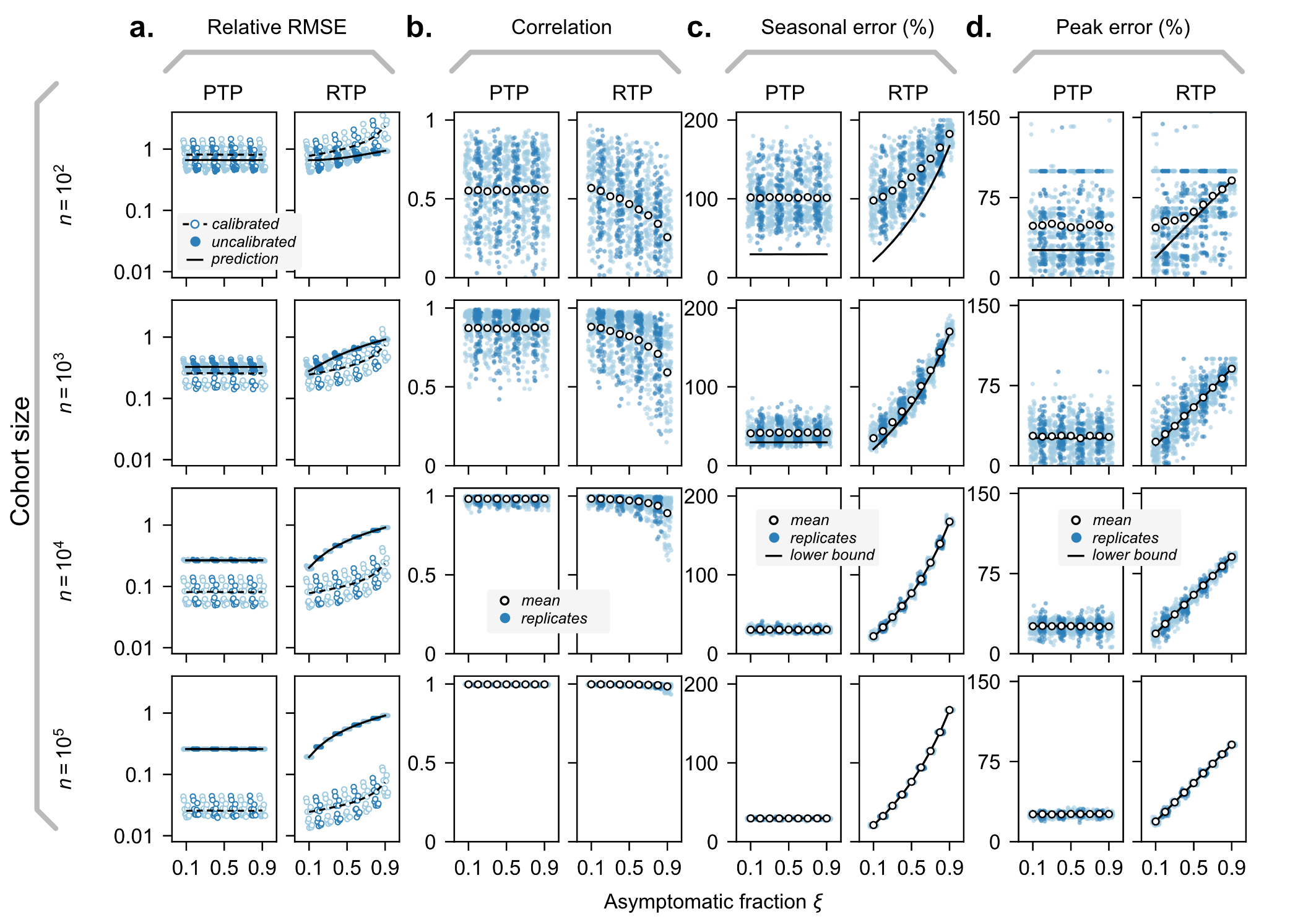}
    \caption{\textbf{Cohort size reduces the sampling noise but not the plateau set by the observation bias.} Agent-based model, PTP and RTP at full compliance, against the asymptomatic fraction $\xi$. Rows: cohort size \ncohort per million population. \textbf{a.}~Relative RMSE of the estimator over the replicates (Eq.~\ref{eq:rbias_rrmse}), one symbol per ground truth: uncalibrated estimator $\hat I_w$ (filled) and calibrated estimator $\hat I_w/\theta$ (open). Lines: Eq.~\ref{eq:mse_decomposition} without fitted parameters (solid: uncalibrated, dashed: calibrated). \textbf{b--d.}~The three descriptive statistics of single estimates: \rcorr (\textbf{b}), \smape (\textbf{c}), and \epeak (\textbf{d}). Each dot is one replicate of one ground truth (ten randomly chosen replicates per ground truth are drawn), and the white circles mark the mean over all replicates and ground truths at each $\xi$. The black lines in (\textbf{c}) and (\textbf{d}) are the lower bounds that the observation bias sets on the mean error (Eq.~\ref{eq:floors}). Horizontal jitter and alternating shades of blue separate contiguous values of $\xi$.}    
    \label{fig:Figure_2}
\end{figure}

In terms of the estimator, the cohort size acts on the variance and not on the bias. The relative bias is $-(1-\theta)$ at every cohort size: $-25.8\%$ under PTP for all \ncohort and all $\xi$, and from $-19\%$ at $\xi=0.1$ to $-91\%$ at $\xi=0.9$ under RTP. The variance follows its exact form (Supplementary Eq.~\ref{eq:moments}) within 1\% for the three protocols and all cohort sizes, and the form without corrections (Eq.~\ref{eq:estimator_moments}) within 4\% for $\ncohort\leq10^{4}$ (Supplementary Table~\ref{tab:variance_forms}). Accordingly, the relative RMSE of the uncalibrated estimator decreases with the cohort size only down to the observation bias (Fig.~\ref{fig:Figure_2}a, filled symbols). Calibration removes this lower bound (open symbols): the relative RMSE of the calibrated estimator decreases as $\ncohort^{-1/2}$. For the smallest cohorts, however, calibration increases the error, because it enlarges the sampling noise by $1/\theta$ while the bias it removes is the smaller part of the error. The predictions of Eq.~\ref{eq:mse_decomposition} (lines) contain no fitted parameter. They agree with the measurements except for the calibrated PTP estimator at $\ncohort=10^5$ (Supplementary Section~\ref{sup_secc:weekly}).

The three descriptive statistics show the same behavior for single estimates (Fig.~\ref{fig:Figure_2}b--d). They vary strongly across replicates, especially for small cohorts. The scatter in Fig.~\ref{fig:Figure_2} reflects the variation between the ten ground truths per value of $\xi$ and, within each ground truth, the sampling noise alone. Even for the smallest cohorts (0.01\% of the population), average correlations are moderate, yet their values across replicates span most of the range from 0 to 1. Larger cohorts rapidly reduce this spread under both PTP and RTP. However, RTP requires larger cohorts to compensate for $\xi$: only symptomatic infections trigger its tests, so its effective cohort size is $\ncohort(1-\xi)s_{\mathrm{RTP}}$ (Eq.~\ref{eq:neff}). The mean peak error across replicates (white circles in Fig.~\ref{fig:Figure_2}d) tends toward the lower bound set by observation bias in Eq.~\ref{eq:floors} (line in Fig.~\ref{fig:Figure_2}d). Single replicates scatter on both sides of this line, since the sampling noise of a replicate can compensate for part of its bias; for $\ncohort\geq10^{3}$, about half lie below it (44 to 56\% at each value of $\xi$). Under PTP, the plateau of the peak error is 25.8\%, i.e., $100(1-q_{\mathrm{PTP}})$ with $q_{\mathrm{PTP}}$ of Supplementary Table~\ref{tab:constants}, and is unaffected by $\xi$. Under RTP, the error grows linearly with $\xi$, because $\theta$ is linear in $\xi$. The mean seasonal error behaves similarly and tends to its own lower bound (line in Fig.~\ref{fig:Figure_2}c). For both errors, larger cohorts quickly reduce the sampling noise, but the plateau remains, since $\theta$ does not depend on \ncohort.

\clearpage
\subsection{Correlation and precision depend on the study design only through the effective cohort size}\label{secc:results_shape}

According to Eqs.~\ref{eq:estimator_moments} and~\ref{eq:collapse}, the relative precision of the estimate and its correlation with the truth depend on the design only through \neff. Under PTP, $\neff=\ncohort\,\pComp\,q_{\mathrm{PTP}}$, so the iso-correlation curves in the plane of cohort size and compliance are the hyperbolas $\ncohort\pComp=\mathrm{const}$. Under MTP, $\neff=\ncohort\,(a+b)^2/(a+b/\propCR)$. We measured the three constants of Section~\ref{secc:channel} (Supplementary Table~\ref{tab:constants}): $q_{\mathrm{PTP}}=0.742$ is independent of $\xi$, $a$ is proportional to $1-\xi$, and $b$ increases with $\xi$, as more infections are left for the random-testing component.

\begin{figure}[!h]
    \centering
    \includegraphics[width=180mm]{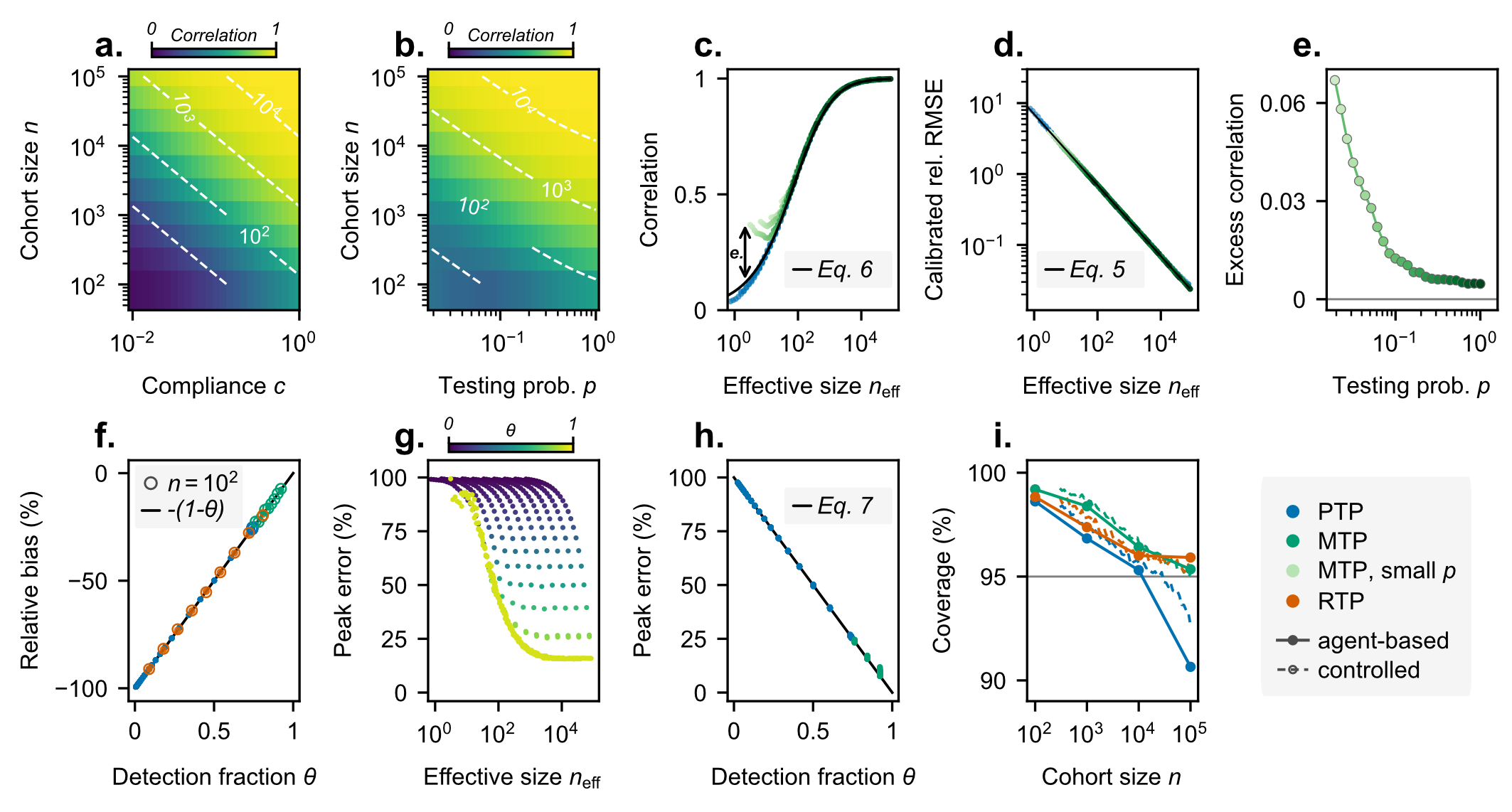}
\caption{\textbf{Correlation and precision depend on the design only through the effective cohort size, and the observation bias sets the peak error.} Agent-based model. Each cell is the mean over ten ground truths with 100 replicates each, and cohort sizes \ncohort are per million population. Lines are closed forms without fitted parameters. \textbf{a,b.}~Correlation \rcorr over the compliance grid of PTP (\textbf{a}) and the random-testing grid of MTP (\textbf{b}) at $\xi=0.5$, with iso-\neff contours (dashed, Eq.~\ref{eq:neff}). \textbf{c.}~Every cell of both grids against \neff, with Eq.~\ref{eq:collapse} for $r_\infty=1$ (line). MTP cells are shaded from pale to dark as \propCR increases. \textbf{d.}~Relative RMSE of the calibrated estimator $\hat I_w/\theta$ for the cells of (\textbf{c}), with Eq.~\ref{eq:mse_decomposition} (line). \textbf{e.}~Excess correlation, i.e., the departure of the MTP cells from the line of (\textbf{c}), averaged over the ten cohort sizes at each \propCR. \textbf{f.}~Relative bias of the uncalibrated estimator against $\theta$, with the line $-(1-\theta)$. Filled symbols: the 318 design cells at $\ncohort=10^5$ (PTP grid, MTP grid, and RTP at nine $\xi$). Open symbols: PTP, RTP and MTP ($\propCR=0.25$) at nine $\xi$ and $\ncohort=10^2$. \textbf{g.}~Peak error \epeak of the cells of (\textbf{c}), colored by $\theta$. \textbf{h.}~Peak error of the 798 cells with $\neff>2000$ (PTP grid at nine values of $\xi$, MTP grid at three) against $\theta$, with Eq.~\ref{eq:floors} (line). \textbf{i.}~Coverage of the true weekly incidence by the 95\% gamma interval of the calibrated estimator, built from a single replicate. Solid lines: agent-based model, mean over the 90 ground truths. Dashed lines: controlled model at the baseline, mean over 8 epidemics. The horizontal line is the nominal level.}  
    \label{fig:Figure_3}
\end{figure}

Fig.~\ref{fig:Figure_3}a--d confirm this prediction on the two design grids at $\xi=0.5$. The iso-\neff curves computed from these moments follow the level sets of the measured correlation on both grids (Fig.~\ref{fig:Figure_3}a,b), and the cells of each grid fall on one curve when plotted against \neff, i.e., they collapse (Fig.~\ref{fig:Figure_3}c). The line in Fig.~\ref{fig:Figure_3}c is Eq.~\ref{eq:collapse} without fitted constants, i.e., with $r_\infty=1$ and $\kappa$ computed from the true curve of each ground truth. The relative RMSE of the calibrated estimator of the same cells falls on the single curve of Eq.~\ref{eq:mse_decomposition} and is within 10\% of it (Fig.~\ref{fig:Figure_3}d). 

Two statements commonly made about cohort surveillance can thus be expressed quantitatively. First, the precision and the correlation under limited compliance depend on \ncohort and \pComp only through their product. Second, \ncohort and the random-testing probability \propCR are interchangeable through \neff within the implemented design space.

Below $\propCR\approx0.1$, the MTP correlation lies above the curve in Fig.~\ref{fig:Figure_3}c by up to 0.07 on average across the ten cohort sizes (Fig.~\ref{fig:Figure_3}e), showing that single MTP estimates follow the temporal pattern better than \neff predicts. However, the precision does not show this departure: the relative RMSE of the calibrated MTP estimate follows \neff at every \propCR (Fig.~\ref{fig:Figure_3}d). The departure is therefore a property of the correlation as a statistic of single estimates, and not of the variance of the estimator. The MTP estimator combines two components. First, the symptom-triggered component, at unit weight, contributes almost all of the signal at small \propCR with little noise. Second, the rare random-testing component, of weight $1/\propCR$, contributes most of the variance through a few heavily weighted detections. These rare detections dominate the variance of the estimator, whereas most replicates contain few of them and therefore follow the truth more closely than the variance suggests. The same mechanism drives the initial decline in correlation with \propCR in Supplementary Fig.~\ref{fig:Figure_S2}, as the first random detections enter the estimate with large weights and make it noisier.

\clearpage
\subsection{The observation bias sets a lower bound on the error}\label{secc:results_level}

The relative bias of the estimator is $-(1-\theta)$, independent of \ncohort (Eq.~\ref{eq:estimator_moments}). Fig.~\ref{fig:Figure_3}f shows it against the detection fraction measured on the infections, for the 318 design cells of the three protocols at $\ncohort=10^5$ and for the cohort-size grid at $\ncohort=10^2$. All cells lie on the line $-(1-\theta)$, with a largest deviation of 1.2 percentage points at $\ncohort=10^2$. Since $\theta$ is measured on the infections of the same simulations, this agreement verifies the estimator and its implementation. The informative part of the statement is $\theta$ itself, which follows from the protocol, as the measured values agree with $\pComp\,q_{\mathrm{PTP}}$ under PTP and with $(1-\xi)\,s_{\mathrm{RTP}}$ under RTP within 0.001. Under MTP, raising the random-testing probability fifty-fold changes the relative bias by only 0.1 percentage points (Supplementary Table~\ref{tab:constants}), confirming that $\theta=\E[X^{\mathrm{MTP}}]$ does not depend on \propCR.

For single estimates, Eq.~\ref{eq:floors} states that, as the cohort grows, the peak error tends to $100\,|1-\theta|$. Fig.~\ref{fig:Figure_3}g,h confirm it on the same grids. Plotted against \neff, the peak error separates into a family of curves ordered by $\theta$, each decreasing to its own plateau (Fig.~\ref{fig:Figure_3}g). The plateaus of the 798 cells with $\neff>2000$ follow the line $100(1-\theta)$ with a root-mean-square deviation of 0.6 percentage points and without fitted parameters (Fig.~\ref{fig:Figure_3}h).

The confidence interval of the uncalibrated estimator, built from a single cohort, is centered on an estimate whose expectation is $\theta I_w$ and not $I_w$. Its coverage of the true weekly incidence therefore decreases to zero as the cohort grows. After calibration with the known $\theta$, the 95\% gamma interval covers the truth in 95 to 99\% of the cases for the three protocols in both models (Fig.~\ref{fig:Figure_3}i). The exception is PTP with the largest cohorts, where coverage decreases to 91\% in the agent-based model and 93\% in the controlled model at $\ncohort=10^5$. There, a few-percent variation in the weekly detection fraction is no longer negligible compared with the sampling noise (Supplementary Section~\ref{sup_secc:weekly}). The interval is conservative for small cohorts.

The lower bound of Eq.~\ref{eq:floors} has two limitations. First, it becomes a poorer approximation as $\theta$ approaches one when the detection fraction varies within the season (Supplementary Section~\ref{sup_secc:weekly}). Second, the seasonal error contains an additional factor $2/(1+\theta)$ and, as an average that includes low-incidence weeks, converges more slowly to its lower bound than the peak error does. For this reason, Fig.~\ref{fig:Figure_3}g,h compare the lower bound with the peak error only. For the controlled model, Supplementary Section~\ref{sup_secc:derivation} compares the lower bounds of both errors with the measured plateaus of Fig.~\ref{fig:Figure_4}c,d.

\clearpage
\subsection{MTP can match PTP with fewer scheduled tests}\label{secc:results_breakeven}

\begin{figure}[!h]
    \centering
    \includegraphics[width=160mm]{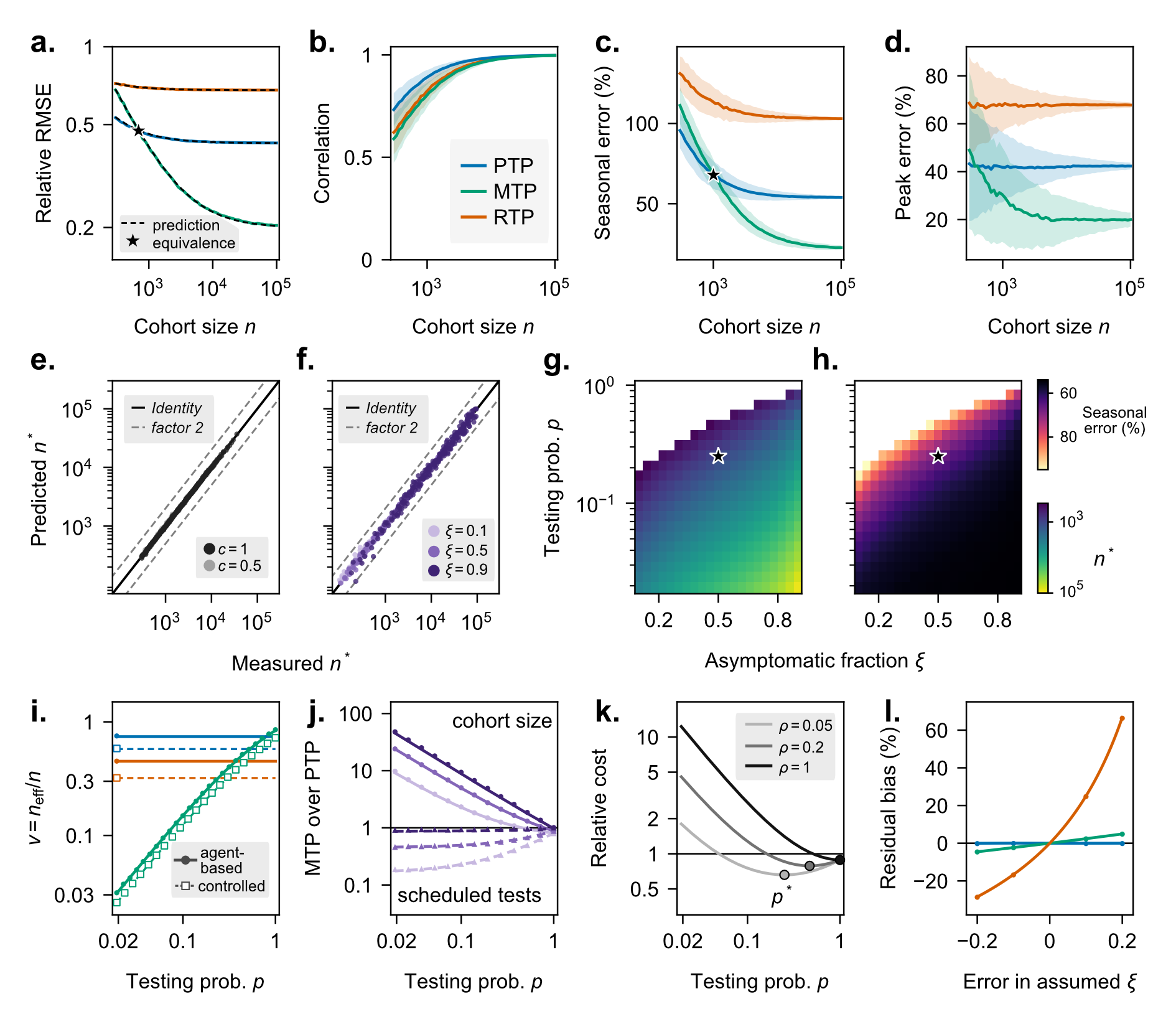}
    \caption{\textbf{Above the equivalence cohort size, MTP has a smaller error than PTP, and after calibration it matches the precision of PTP with fewer scheduled tests.} Cohort sizes \ncohort are per million population. \textbf{a--d.}~Relative RMSE of the uncalibrated estimator (\textbf{a}), correlation (\textbf{b}), seasonal error (\textbf{c}) and peak error (\textbf{d}) in the controlled model at the baseline $\xi=0.5$, $\propCR=0.25$, $\pComp=1$, as the mean over 8 epidemics with 100 replicates each. The bands show one standard deviation across the 8 epidemics (\textbf{a}) and across the replicates within an epidemic (\textbf{b--d}). The dashed lines in (\textbf{a}) are Eq.~\ref{eq:mse_decomposition}. Stars in (\textbf{a}) and (\textbf{c}) mark the measured crossing of MTP and PTP. \textbf{e.}~Equivalence cohort size from Eq.~\ref{eq:nstar_mse} against the measured crossing in the controlled model, for both compliance levels. The solid line is the identity, and the dashed lines mark a factor of two. \textbf{f.}~The same in the agent-based model, one point per ground truth and \propCR. \textbf{g.}~Equivalence cohort size for the seasonal error over the $(\xi,\propCR)$ grid at $\pComp=1$. Cells in which the two error curves do not cross inside the cohort grid are left blank, and the star marks the baseline. \textbf{h.}~Seasonal error at the equivalence point, on the same cells. \textbf{i--l.}~Participants against tests after calibration (Supplementary Section~\ref{sup_secc:effort}). Lines are closed forms, and symbols are simulations. \textbf{i.}~Effective cohort size per participant, $\nu=\neff/\ncohort$, at $\xi=0.5$, in both models. \textbf{j.}~Cohort ratio (solid) and scheduled-test ratio (dashed) of MTP over PTP at equal precision, agent-based model. \textbf{k.}~Cost per unit of \neff of MTP relative to PTP at $\xi=0.5$, agent-based model. Dots mark the optimal \propCR. \textbf{l.}~Residual bias of the calibrated estimate when $\theta$ is computed with a misjudged $\xi$ (true value 0.5), agent-based model.}
\label{fig:Figure_4}
\end{figure}

Compared with PTP, MTP has smaller observation bias because symptomatic infections are tested at onset, and the remaining ones can still be detected by a random test. It also has larger sampling noise, because the $1/\propCR$ weights of its random tests give a few detections a large contribution to the estimate (Fig.~\ref{fig:Figure_4}a--d). The error curves of the two protocols therefore cross at the equivalence cohort size, above which MTP has the smaller error (stars in Fig.~\ref{fig:Figure_4}a,c). For the mean squared error, the equivalence cohort size follows in closed form and without fitted constants (Eq.~\ref{eq:nstar_mse}), and the crossings measured in both models agree with it (Fig.~\ref{fig:Figure_4}e,f). Supplementary Section~\ref{sup_secc:equivalence} provides the derivation and the agreement with the measurements. The equivalence cohort size depends on the error considered: at the baseline, about 1,000 participants per million population for the seasonal error, 690 for the mean squared error, and 360 for the peak error. A study sized for the peak error may therefore be undersized for the seasonal one. The equivalence cohort size also varies with the design by more than two orders of magnitude over the $(\xi,\propCR)$ grid, and at small $\xi$ and large \propCR, MTP has the smaller error at every cohort size of the grid (Fig.~\ref{fig:Figure_4}g,h).

The equivalence above concerns the uncalibrated estimator. After calibration, the bias terms vanish, and two estimates with the same \neff are equally precise (Section~\ref{secc:metrics}). The choice between PTP and MTP is then one of participants against tests. MTP reaches the precision of PTP with fewer scheduled tests and, in most designs, with a larger cohort (\figref{fig:Figure_4}i,j). In the agent-based model at $\xi=0.5$ and $\propCR=0.25$, a cohort 2.2 times as large under MTP is as precise as one under PTP, but with only 56\% of the scheduled tests of PTP. At its optimal \propCR, MTP also has the lower cost per unit of \neff for every ratio $\rho$ of the cost of a participant to that of a season of weekly tests in our simulations (\figref{fig:Figure_4}k). Its calibration is robust to a misjudged asymptomatic fraction: an error of 0.1 in $\xi$ biases the calibrated estimate by $\pm2.4\%$ under MTP, against $-17\%$ or $+25\%$ under RTP (\figref{fig:Figure_4}l, Supplementary Section~\ref{sup_secc:effort}).

\clearpage
\section{Discussion}

We examined how accurately and how precisely a cohort estimates the incidence of a respiratory epidemic that, by assumption, it does not perturb. The two moments of the detection weight $X$ (Section~\ref{secc:channel}, Table~\ref{tab:variables}) govern the incidence estimate: \neff sets the precision, and thereby the correlation, and $\theta$ sets the bias, i.e., the magnitude. Three consequences follow for cohort design.

First, for seasonal mild respiratory diseases and under the conditions considered here, \ncohort should reach at least 1,000 to 10,000 participants, depending on $\xi$ and the protocol (Fig.~\ref{fig:Figure_2}). This range follows from the precision: a target coefficient of variation $\mathrm{CV}$ of the weekly estimate requires $\neff\geq1/(\mathrm{CV}^{2}I_w)$. At the mean weekly incidence of the season in our simulations (about 2\% at $\xi=0.5$), 1,000 participants under PTP give a coefficient of variation of 26\% in the agent-based model, and 10,000 participants one of 8\%. The sampling noise depends on the absolute number of participants and not on the sampled fraction, so a cohort of the same size serves a smaller or a larger population equally well. Statistical representativeness is not required for all epidemiological questions \cite{rothman2013representativeness}, but participants in such studies are volunteers, who are often more health-conscious and might differ from the general population \cite{fry2017comparison} and, in particular, from some risk groups. This can add a selection bias that our uniform draw does not contain.

Second, with respect to correlation, compliance with testing and cohort size are interchangeable: under PTP, \neff depends on them only through their product (Eq.~\ref{eq:collapse}), and so does the precision of the estimate (Fig.~\ref{fig:Figure_3}d). Compliance with weekly reporting in longitudinal respiratory-pathogen studies is often close to 50\% and declines over the season \cite{ortmann2023suitability,rehn2014evaluation}, influenced by reporting burden, perceived risk, access, and trust \cite{bajaj2024covid,bajardi2014determinants,baltrusaitis2017determinants,courdi2023level,smith2021adherence,borek2025acceptability}. Better communication, health literacy \cite{courdi2023level,kettlitz2025self}, and a lower protocol burden (e.g., MTP with small \propCR) may raise compliance. The product $\ncohort\pComp$ provides a quantitative basis to evaluate such investments; unlike cohort size, compliance also lowers the observation bias under PTP.

Third, the observation bias $1-\theta$ is analytically determined by test sensitivity, testing compliance, and disease timescales. Calibration (i.e., dividing the estimated incidence by $\theta$) removes it; cohort size does not. The calibrated estimate has the relative precision set by \neff (Fig.~\ref{fig:Figure_3}d), and its confidence interval reaches the nominal coverage, except under PTP for the largest cohorts (Fig.~\ref{fig:Figure_3}i). Both statements require that each detection is attributed to the week of infection. A cohort that reports in real time knows only the day of the test and must re-date its detections before calibrating, so that the estimate of a week becomes available one week later (Supplementary Section~\ref{sup_secc:weekly}). For the infections considered here, the delay between infection and report is a few days, and the mean delay of the protocol suffices for this. This does not hold in general: for infections with long and variable incubation periods (e.g., mpox \cite{hvid2025relationship}), a detection can belong to any of several previous weeks. The calibrated estimate is only as accurate as the quantities that determine $\theta$, especially $\xi$. For MTP (as defined in the agent-based model), $\theta$ is independent of \propCR, so \propCR can be set to reduce the sampling noise alone. Without calibration, MTP gives the smaller mean squared error only above the equivalence cohort size $n^*$ (Eq.~\ref{eq:nstar_mse}, Fig.~\ref{fig:Figure_4}a,e,f). After calibration, the choice between PTP and MTP is one of participants against tests (Section~\ref{secc:results_breakeven}). At its optimal \propCR, MTP has the lower cost, as long as symptom-triggered tests remain rare (\figref{fig:Figure_4}k and Supplementary Section~\ref{sup_secc:effort}).

Testing protocols should be adaptive: RTP while detections are low, to keep the burden small, and MTP once they rise, with $\xi$ estimated from the random component. Since each protocol has its own $\theta$, each segment of the series is calibrated by its own detection fraction. Calibrated RTP is more precise per participant than MTP at small \propCR unless $\xi$ is large, but a misjudged $\xi$ biases it about ten times more (\figref{fig:Figure_4}l). This matters because undetected asymptomatic infections can cause severe underestimation \cite{wu2020substantial,sah2021asymptomatic}, and pathogen properties may shift seasonally or for emerging threats \cite{contreras2023model,orostica2022new}.

Our results rest on four assumptions that real cohorts may violate. First, testing and infection do not alter behavior, and, in the agent-based model, symptomatic participants always test. This restricts the results to mild infections: in severe disease, positive tests prompt isolation, symptoms reduce contacts, and negative results may cause risk compensation \cite{contreras2021challenges,contreras2021low,wagner2025societal,mueller2025paradox}. Under the same assumption, we analyzed the observation in isolation. The value of the estimate for public health also depends on the models that interpret it and on the measures that follow. Second, we assumed weekly scheduled tests and an idealized sensitivity profile and availability. Pathogens with short detectability, e.g., influenza \cite{fielding2014systematic}, need shorter intervals (Supplementary Section~\ref{sup_secc:test_timing}), and a misspecified profile biases $\theta$. Third, compliance and the asymptomatic fraction are constant over the season and across age groups, and participants are drawn as individuals and not by household. A compliance that declines over the season \cite{ortmann2023suitability,rehn2014evaluation}, or an age composition of the infections that shifts while the asymptomatic fraction varies by age \cite{davies2020age, sah2021asymptomatic}, makes $\theta$ vary from week to week. Calibration then needs the weekly values of \pComp and $\xi$. Fourth, we assumed tests with perfect specificity; false-positive results would add a contribution to the estimate that does not decrease with the incidence.

\section{Conclusion}

Two quantities determine the accuracy and the precision of the incidence estimates: observation bias, set by the detection fraction, and sampling noise, set by the effective cohort size; only the latter decreases with cohort size. Cohort-based infectious disease surveillance with self-testing and digital reporting shows promise as a complement to traditional surveillance because of its adaptability. Protocols should be evaluated not only for accuracy and precision metrics, but also for timeliness, cost, equity, and implementability in real-world settings, especially for MTP with random testing. Sustaining such an infrastructure requires that it provides broad value beyond periods of acute public health threat \cite{contreras2026mechanics}.

%TC:ignore
\section*{Author Contributions}
% Using the CReDiT statement. https://www.elsevier.com/authors/policies-and-guidelines/credit-author-statement

(RK: Robyn J.\,N. Kettlitz; FF: Fanshu Fang; AD-S: Anamar\'ia Daza-Sanchez; JS: Janik Suer; DM-O: David Medina-Ortiz; ZZ: Zhongliang Zhao; StC: Stefanie Castell; AK: Andr\'e Karch; VJ: Veronika K. Jaeger; AO-N: Alvaro Olivera-Nappa; KYO: Karen Y. Or\'ostica; SC: Seba Contreras)\\[0.5\baselineskip]
Conceptualization: RK, SC\\
Data curation: FF, SC\\
Formal analysis: RK, FF, AO-N, SC\\
Funding acquisition: AD-S, DM-O, AK, VJ, KYO, SC\\
Investigation: RK, AD-S, SC\\
Methodology: RK, KYO, SC\\
Project administration: KYO, SC\\
Resources: JS, AK, VJ, SC\\
Software: FF, SC\\
Supervision: RK, ZZ, StC, KYO, SC\\
Validation: RK, AD-S, JS, DM-O, ZZ, AK, VJ, AO-N, KYO, SC\\
Visualization: FF, RK, KYO, SC\\
Writing - Original Draft: RK, FF, AD-S, AO-N, KYO, SC\\
Writing - Review \& Editing: RK, FF, AD-S, JS, DM-O, ZZ, StC, AK, VJ, AO-N, KYO, SC\\

\section*{Code Availability}
All code to reproduce the analysis and figures shown in the manuscript and the Supplementary Material is available online on GitHub: \url{https://github.com/seba-contreras/epi_surveillance_reliability}. Documentation and tutorials for GEMS are available at \url{https://immidd.github.io/GEMS/stable/}.

\section*{Funding}
The work of AK, VJ and JS is supported by the Federal Ministry of Education and Research (BMBF)/Federal Ministry of Research, Technology and Space (BMFTR) via OptimAgent (funding number: 031L0299J), RESPINOW (funding number: 031L0298F), PREPARED (funding number: 100665502), NUM-SAR (funding number: 01KX2521), by the German Research Foundation (DFG) via EpiAdaptDiag (funding number: KA 5361/1-1), by the Volkswagen Stiftung via the INFRALINK project, and by the Innovative Medical Research at the University of Münster (IMF) via GetCoSy (funding number: JÄ 122318). A.D. acknowledges funding from ANID, Chile, through FONDECYT Iniciación 2023 (Folio 11230208) and the Centre for Biotechnology and Bioengineering (CeBiB) through PIA projects FB0001 and AFB240001. DM-O acknowledges funding from FONDECYT Iniciación 11250295. KYO acknowledges funding from FONDECYT Iniciación 11241185. RK was funded by the European Union. Views and opinions expressed are however, those of the author(s) only and do not necessarily reflect those of the European Union or the granting authority European Union's Horizon Europe research and innovation programme. Neither the European Union nor the granting authority can be held responsible for them. The PCR-4-ALL project has received funding under the Horizon Europe research and innovation programme (the grant agreement No 101095606). 

\section*{Acknowledgments}
We thank the PCR-4-ALL study group for their feedback on the final draft of this manuscript. PCR-4-ALL study group members: Xavier Casadevall i Solvas, Dragana Spasic, Zhiyuan Ma, Carolina J. Klett-Tammen, Vanessa Melhorn, Catia Nicodemo, Javier Martinez-Picado, Elisabet Fernández Rosas, Sara Morón López, María del Carmen García-Guerrero, Maria C. Puertas.

\section*{Declarations}
\begin{description}
    \item[\textbf{Use of Generative AI and AI-assisted technologies}] ChatGPT, Gemini PRO, and Grammarly PRO AI assisted with writing and grammar checks in the text, and GitHub Copilot and Claude Code served as coding assistants. The authors assume full responsibility for the final content of the article.
    \item[\textbf{Conflict of Interest}] The authors declare that they have no conflict of interest.
\end{description}
%\bibliographystyle{unsrt}
%\bibliography{revised_references}

\begin{thebibliography}{10}

\bibitem{brett2025collateral}
Tobias~S Brett and Pejman Rohani.
\newblock Collateral effects of {COVID-19} pandemic control on the {US} infectious disease landscape.
\newblock {\em Science}, 390(6772):510--515, 2025.

\bibitem{medley2017emerging}
Graham~F Medley and Anna Vassall.
\newblock When an emerging disease becomes endemic.
\newblock {\em Science}, 357(6347):156--158, 2017.

\bibitem{contreras2023emergency}
Seba Contreras, Emil~N Iftekhar, and Viola Priesemann.
\newblock From emergency response to long-term management: the many faces of the endemic state of {COVID-19}.
\newblock {\em The Lancet Regional Health--Europe}, 30:100664, 2023.

\bibitem{massaro2018resilience}
Emanuele Massaro, Alexander Ganin, Nicola Perra, Igor Linkov, and Alessandro Vespignani.
\newblock Resilience management during large-scale epidemic outbreaks.
\newblock {\em Scientific reports}, 8(1):1859, 2018.

\bibitem{leung2021transmissibility}
Nancy~HL Leung.
\newblock Transmissibility and transmission of respiratory viruses.
\newblock {\em Nature Reviews Microbiology}, 19(8):528--545, 2021.

\bibitem{Perofsky2024Impacts}
Amanda~C. Perofsky, Chelsea~L. Hansen, Roy Burstein, Shanda Boyle, Robin Prentice, Cooper Marshall, David Reinhart, Ben Capodanno, Melissa Truong, Kristen Schwabe-Fry, Kayla Kuchta, Brian Pfau, Zack Acker, Jover Lee, Thomas~R. Sibley, Evan McDermot, Leslie Rodriguez-Salas, Jeremy Stone, Luis Gamboa, Peter~D. Han, Amanda Adler, Alpana Waghmare, Michael~L. Jackson, Michael Famulare, Jay Shendure, Trevor Bedford, Helen~Y. Chu, Janet~A. Englund, Lea~M. Starita, and C{\'e}cile Viboud.
\newblock Impacts of human mobility on the citywide transmission dynamics of 18 respiratory viruses in pre- and post-{COVID-19} pandemic years.
\newblock {\em Nature Communications}, 15(1):4164, 2024.

\bibitem{gomez2021uncertain}
Gabriela~B Gomez, Cedric Mah{\'e}, and Sandra~S Chaves.
\newblock Uncertain effects of the pandemic on respiratory viruses.
\newblock {\em Science}, 372(6546):1043--1044, 2021.

\bibitem{Pei2021Optimizing}
Sen Pei, Xian Teng, Paul Lewis, and Jeffrey Shaman.
\newblock Optimizing respiratory virus surveillance networks using uncertainty propagation.
\newblock {\em Nature Communications}, 12(1):222, 2021.

\bibitem{kumari2026hitchhiker}
Kiran Kumari, Sarah~C Kramer, and Matthieu~Domenech de~Cell{\`e}s.
\newblock Hitchhiker bias distorts symptom-based surveillance of infectious diseases.
\newblock {\em medRxiv}, 2026.
\newblock Preprint.

\bibitem{domenech2026comparison}
Matthieu~Domenech de~Cell{\`e}s and Sarah~C Kramer.
\newblock A comparison of observation models for statistical inference of emerging disease transmission dynamics: Application to {SARS-CoV-2}.
\newblock {\em medRxiv}, 2026.
\newblock Preprint.

\bibitem{swaan2018timeliness}
Corien Swaan, Anouk van~den Broek, Mirjam Kretzschmar, and Jan~Hendrik Richardus.
\newblock Timeliness of notification systems for infectious diseases: A systematic literature review.
\newblock {\em PloS one}, 13(6):e0198845, 2018.

\bibitem{gibbons2014underreporting}
Cheryl~L. Gibbons, Marie-Jos{\'e}e~J. Mangen, Dietrich Plass, Arie~H. Havelaar, Russell~John Brooke, Piotr Kramarz, Karen~L. Peterson, Anke~L. Stuurman, Alessandro Cassini, Eric~M. F{\`e}vre, and Mirjam E.~E. Kretzschmar.
\newblock Measuring underreporting and under-ascertainment in infectious disease datasets: a comparison of methods.
\newblock {\em BMC Public Health}, 14(1):147, 2014.

\bibitem{galanti2020careseeking}
Marta Galanti, Devon Comito, Chanel Ligon, Benjamin Lane, Nelsa Matienzo, Sadiat Ibrahim, Atinuke Shittu, Eudosie Tagne, Ruthie Birger, Minhaz Ud-Dean, Ioan Filip, Haruka Morita, Raul Rabadan, Simon Anthony, Greg~A. Freyer, Peter Dayan, Bo~Shopsin, and Jeffrey Shaman.
\newblock Active surveillance documents rates of clinical care seeking due to respiratory illness.
\newblock {\em Influenza and Other Respiratory Viruses}, 14(5):499--506, 2020.

\bibitem{bergeri2022seroprevalence}
Isabel Bergeri, Mairead~G. Whelan, Harriet Ware, Lorenzo Subissi, Anthony Nardone, Hannah~C. Lewis, Zihan Li, Xiaomeng Ma, Marta Valenciano, Brianna Cheng, et~al.
\newblock Global {SARS-CoV-2} seroprevalence from {January} 2020 to {April} 2022: A systematic review and meta-analysis of standardized population-based studies.
\newblock {\em PLOS Medicine}, 19(11):e1004107, 2022.

\bibitem{rodiah2023age}
Isti Rodiah, Patrizio Vanella, Alexander Kuhlmann, Veronika~K Jaeger, Manuela Harries, Gerard Krause, Andre Karch, Wolfgang Bock, and Berit Lange.
\newblock Age-specific contribution of contacts to transmission of {SARS-CoV-2} in {Germany}.
\newblock {\em European Journal of Epidemiology}, 38(1):39--58, 2023.

\bibitem{Teague2018Retention}
Samantha Teague, George~J. Youssef, Jacqui~A. Macdonald, Emma Sciberras, Adrian Shatte, Matthew Fuller-Tyszkiewicz, Chris Greenwood, Jennifer McIntosh, Craig~A. Olsson, and Delyse Hutchinson.
\newblock Retention strategies in longitudinal cohort studies: a systematic review and meta-analysis.
\newblock {\em BMC Medical Research Methodology}, 18(1):151, 2018.

\bibitem{morales2025responsive}
Ivonne Morales, Van~K{\'i}nh Nguyen, Mirna Abd~El Aziz, Ayten Sultanli, Till B{\"a}rnighausen, Heiko Becher, Sandra Ciesek, Beate Kampmann, Berit Lange, Jan Rupp, Simone Scheithauer, et~al.
\newblock Responsive population-based cohorts as platforms for characterising pathogen-and population-level infection dynamics for epidemic prevention, preparedness and response.
\newblock {\em Eurosurveillance}, 30(25):2400255, 2025.

\bibitem{rothman2013representativeness}
Kenneth~J Rothman, John~EJ Gallacher, and Elizabeth~E Hatch.
\newblock Why representativeness should be avoided.
\newblock {\em International Journal of Epidemiology}, 42(4):1012--1014, 2013.

\bibitem{heise2022Putting}
Jana-K Heise, Robert Dey, Marcelo Emmerich, Yvonne Kemmling, Sabrina Sistig, G{\'e}rard Krause, and Stefanie Castell.
\newblock Putting digital epidemiology into practice: {PIA}- {Prospective Monitoring and Management Application}.
\newblock {\em Informatics in Medicine Unlocked}, 30:100931, 2022.

\bibitem{ortmann2023suitability}
Julia Ortmann, Jana-Kristin Heise, Irina Janzen, Felix Jenniches, Yvonne Kemmling, Cornelia Fr{\"o}mke, and Stefanie Castell.
\newblock Suitability and user acceptance of the {eResearch} system ``{Prospective Monitoring and Management App} ({PIA})''---the example of an epidemiological study on infectious diseases.
\newblock {\em PLoS One}, 18(1):e0279969, 2023.

\bibitem{rane2026prospective}
Madhura~S Rane, Kate Penrose, McKaylee~M Robertson, Subha Balasubramanian, Amanda Berry, Sarah~G Kulkarni, Kristen~E Allen, Laura Puzniak, Frank~R Ernst, Joann Zamparo, et~al.
\newblock {Prospective Respiratory Outcomes from Tracking and Evaluating Community-based TeSting} ({Project PROTECTS}): a community-based, prospective study of acute respiratory infections among adults across the {USA} -- cohort profile.
\newblock {\em BMJ Open}, 16(4):e114530, 2026.

\bibitem{cantarelli2014representativeness}
Pietro Cantarelli, Marion Debin, Cl{\'e}ment Turbelin, Chiara Poletto, Thierry Blanchon, Alessandra Falchi, Thomas Hanslik, Isabelle Bonmarin, Daniel Levy-Bruhl, Alessandra Micheletti, et~al.
\newblock The representativeness of a {European} multi-center network for influenza-like-illness participatory surveillance.
\newblock {\em BMC public health}, 14(1):984, 2014.

\bibitem{marshall2015formalizing}
Brandon~DL Marshall and Sandro Galea.
\newblock Formalizing the role of agent-based modeling in causal inference and epidemiology.
\newblock {\em American journal of epidemiology}, 181(2):92--99, 2015.

\bibitem{tracy2018agent}
Melissa Tracy, Magdalena Cerd{\'a}, and Katherine~M Keyes.
\newblock Agent-based modeling in public health: current applications and future directions.
\newblock {\em Annual review of public health}, 39:77--94, 2018.

\bibitem{contreras2023model}
Sebastian Contreras, Karen~Y Or{\'o}stica, Anamaria Daza-Sanchez, Joel Wagner, Philipp D{\"o}nges, David Medina-Ortiz, Matias Jara, Ricardo Verdugo, Carlos Conca, Viola Priesemann, et~al.
\newblock Model-based assessment of sampling protocols for infectious disease genomic surveillance.
\newblock {\em Chaos, Solitons \& Fractals}, 167:113093, 2023.

\bibitem{mueller2025paradox}
Laura Müller, Piklu Mallick, Antonio~B. Marín-Carballo, Philipp Dönges, Robyn J.~N. Kettlitz, Carolina~J. Klett-Tammen, Mirjam Kretzschmar, Viola Priesemann, and Seba Contreras.
\newblock Testing paradox may explain increased observed prevalence of bacterial {STIs} among {MSM} on {HIV PrEP}: A modeling study.
\newblock {\em Proceedings of the National Academy of Sciences}, 122(44):e2524944122, 2025.

\bibitem{ponge2023evaluating}
Johannes Ponge, Dennis Horstkemper, Bernd Hellingrath, Lukas Bayer, Wolfgang Bock, and Andr{\'e} Karch.
\newblock Evaluating parallelization strategies for large-scale individual-based infectious disease simulations.
\newblock In {\em 2023 Winter Simulation Conference (WSC)}, pages 1088--1099. IEEE, 2023.

\bibitem{ponge2024standardized}
Johannes Ponge, Janik Suer, Bernd Hellingrath, and Andr{\'e} Karch.
\newblock A standardized framework for modeling non-pharmaceutical interventions in individual-based infectious disease simulations.
\newblock In {\em 2024 Winter Simulation Conference (WSC)}, pages 1106--1117. IEEE, 2024.

\bibitem{siems2026case}
Inken Siems and Ralf M{\"u}nnich.
\newblock From case counts to probability sampling: Simulation insights into pandemic surveillance.
\newblock {\em Public Health in Practice}, 11:100766, 2026.

\bibitem{vandormael2018incidence}
Alain Vandormael, Adrian Dobra, Till B{\"a}rnighausen, Tulio de~Oliveira, and Frank Tanser.
\newblock Incidence rate estimation, periodic testing and the limitations of the mid-point imputation approach.
\newblock {\em International Journal of Epidemiology}, 47(1):236--245, 2018.

\bibitem{larremore2021test}
Daniel~B Larremore, Bryan Wilder, Evan Lester, Soraya Shehata, James~M Burke, James~A Hay, Milind Tambe, Michael~J Mina, and Roy Parker.
\newblock Test sensitivity is secondary to frequency and turnaround time for covid-19 screening.
\newblock {\em Science advances}, 7(1):eabd5393, 2021.

\bibitem{borek2025acceptability}
Aleksandra~J Borek, Caity Roleston, Runa Lazzarino, Mineli Cooray, Gail Hayward, Nia Roberts, Edward Blandford, Tom Fowler, and Sarah Tonkin-Crine.
\newblock Acceptability of self-sampling and self-testing for infections: a rapid systematic review on public users' views.
\newblock {\em BMC Public Health}, 25(1):695, 2025.

\bibitem{nguyen2022mixed}
Nadia Nguyen, Benjamin Lane, Sangwon Lee, Sharon~Lipsky Gorman, Yumeng Wu, Alicia Li, Helen Lu, Noemie Elhadad, Michael Yin, and Kathrine Meyers.
\newblock A mixed methods study evaluating acceptability of a daily {COVID-19} testing regimen with a mobile-app connected, at-home, rapid antigen test: Implications for current and future pandemics.
\newblock {\em Plos one}, 17(8):e0267766, 2022.

\bibitem{horvitz1952generalization}
D.~G. Horvitz and D.~J. Thompson.
\newblock A generalization of sampling without replacement from a finite universe.
\newblock {\em Journal of the American Statistical Association}, 47(260):663--685, 1952.

\bibitem{kish1965survey}
Leslie Kish.
\newblock {\em Survey Sampling}.
\newblock John Wiley \& Sons, New York, 1965.

\bibitem{fay1997confidence}
Michael~P Fay and Eric~J Feuer.
\newblock Confidence intervals for directly standardized rates: a method based on the gamma distribution.
\newblock {\em Statistics in Medicine}, 16(7):791--801, 1997.

\bibitem{fry2017comparison}
Anna Fry, Thomas~J Littlejohns, Cathie Sudlow, Nicola Doherty, Ligia Adamska, Tim Sprosen, Rory Collins, and Naomi~E Allen.
\newblock Comparison of sociodemographic and health-related characteristics of uk biobank participants with those of the general population.
\newblock {\em American journal of epidemiology}, 186(9):1026--1034, 2017.

\bibitem{rehn2014evaluation}
Moa Rehn, AnnaSara Carnahan, Hanna Merk, Sharon K{\"u}hlmann-Berenzon, Ilias Galanis, Annika Linde, and Olof Nyr{\'e}n.
\newblock Evaluation of an {Internet}-based monitoring system for influenza-like illness in {Sweden}.
\newblock {\em PLoS One}, 9(5):e96740, 2014.

\bibitem{bajaj2024covid}
Sumali Bajaj, Siyu Chen, Richard Creswell, Reshania Naidoo, Joseph~LH Tsui, Olumide Kolade, George Nicholson, Brieuc Lehmann, James~A Hay, Moritz~UG Kraemer, et~al.
\newblock {COVID-19} testing and reporting behaviours in {England} across different sociodemographic groups: a population-based study using testing data and data from community prevalence surveillance surveys.
\newblock {\em The Lancet Digital Health}, 6(11):e778--e790, 2024.

\bibitem{bajardi2014determinants}
Paolo Bajardi, Alessandro Vespignani, Sebastian Funk, Ken~TD Eames, W~John Edmunds, Cl{\'e}ment Turbelin, Marion Debin, Vittoria Colizza, Ronald Smallenburg, Carl~E Koppeschaar, et~al.
\newblock Determinants of follow-up participation in the {Internet}-based {European} influenza surveillance platform {Influenzanet}.
\newblock {\em Journal of medical Internet research}, 16(3):e78, 2014.

\bibitem{baltrusaitis2017determinants}
Kristin Baltrusaitis, Mauricio Santillana, Adam~W Crawley, Rumi Chunara, Mark Smolinski, and John~S Brownstein.
\newblock Determinants of participants' follow-up and characterization of representativeness in {Flu Near You}, a participatory disease surveillance system.
\newblock {\em JMIR public health and surveillance}, 3(2):e18, 2017.

\bibitem{courdi2023level}
Cl{\'e}mentine Courdi, Sahar~Ramazan Ali, Mathieu Pelletier-Dumas, Dietlind Stolle, Anna Dorfman, Jean-Marc Lina, {\'E}ric Lacourse, and Roxane~De la~Sablonni{\`e}re.
\newblock How level of understanding and type of used sources relate to adherence to {COVID-19} public health measures in {Canada}.
\newblock {\em Scientific Reports}, 13(1):13065, 2023.

\bibitem{smith2021adherence}
Louise~E Smith, Henry~WW Potts, Richard Aml{\^o}t, Nicola~T Fear, Susan Michie, and G~James Rubin.
\newblock Adherence to the test, trace, and isolate system in the {UK}: results from 37 nationally representative surveys.
\newblock {\em BMJ}, 372:n608, 2021.

\bibitem{kettlitz2025self}
Robyn Kettlitz, Manuela Harries, Seba Contreras, Jannik Reinecke, Maren~Sophia Wieder, Thomas von Lengerke, Stefanie Castell, Berit Lange, Carolina~J Klett-Tammen, et~al.
\newblock Self-reported poliomyelitis vaccination and documentation in adults indicates high uptake: a digital {German} epidemic panel, {December} 2024.
\newblock {\em BMC Public Health}, 25(1):3514, 2025.

\bibitem{hvid2025relationship}
Ulrik Hvid, Lone Simonsen, Morten Frisch, and Kim Sneppen.
\newblock Relationship dynamics and behavioral adaptations in the control of the 2022 mpox epidemic.
\newblock {\em Proceedings of the National Academy of Sciences}, 122(37):e2502861122, 2025.

\bibitem{wu2020substantial}
Sean~L Wu, Andrew~N Mertens, Yoshika~S Crider, Anna Nguyen, Nolan~N Pokpongkiat, Stephanie Djajadi, Anmol Seth, Michelle~S Hsiang, John~M~Colford Jr, Art Reingold, et~al.
\newblock Substantial underestimation of {SARS-CoV-2} infection in the {United States}.
\newblock {\em Nature communications}, 11(1):4507, 2020.

\bibitem{sah2021asymptomatic}
Pratha Sah, Meagan~C Fitzpatrick, Charlotte~F Zimmer, Elaheh Abdollahi, Lyndon Juden-Kelly, Seyed~M Moghadas, Burton~H Singer, and Alison~P Galvani.
\newblock Asymptomatic {SARS-CoV-2} infection: A systematic review and meta-analysis.
\newblock {\em Proceedings of the National Academy of Sciences}, 118(34):e2109229118, 2021.

\bibitem{orostica2022new}
Karen~Y Or{\'o}stica, Sebastian Contreras, Anamaria Sanchez-Daza, Jorge Fernandez, Viola Priesemann, and {\'A}lvaro Olivera-Nappa.
\newblock New year, new {SARS-CoV-2} variant: Resolutions on genomic surveillance protocols to face {Omicron}.
\newblock {\em The Lancet Regional Health--Americas}, 7:100203, 2022.

\bibitem{contreras2021challenges}
Sebastian Contreras, Jonas Dehning, Matthias Loidolt, Johannes Zierenberg, F~Paul Spitzner, Jorge~H Urrea-Quintero, Sebastian~B Mohr, Michael Wilczek, Michael Wibral, and Viola Priesemann.
\newblock The challenges of containing {SARS-CoV-2} via test-trace-and-isolate.
\newblock {\em Nature Communications}, 12(1):378, 2021.

\bibitem{contreras2021low}
Sebastian Contreras, Jonas Dehning, Sebastian~B Mohr, Simon Bauer, F~Paul Spitzner, and Viola Priesemann.
\newblock Low case numbers enable long-term stable pandemic control without lockdowns.
\newblock {\em Science advances}, 7(41):eabg2243, 2021.

\bibitem{wagner2025societal}
Joel Wagner, Simon Bauer, Sebastian Contreras, Luk Fleddermann, Ulrich Parlitz, and Viola Priesemann.
\newblock Societal self-regulation induces complex infection dynamics and chaos.
\newblock {\em Physical Review Research}, 7(1):013308, 2025.

\bibitem{fielding2014systematic}
James~E Fielding, Heath~A Kelly, Geoffry~N Mercer, and Kathryn Glass.
\newblock Systematic review of influenza {A(H1N1)pdm09} virus shedding: duration is affected by severity, but not age.
\newblock {\em Influenza and Other Respiratory Viruses}, 8(2):142--150, 2014.

\bibitem{davies2020age}
Nicholas~G Davies, Petra Klepac, Yang Liu, Kiesha Prem, Mark Jit, and Rosalind~M Eggo.
\newblock Age-dependent effects in the transmission and control of covid-19 epidemics.
\newblock {\em Nature medicine}, 26(8):1205--1211, 2020.

\bibitem{contreras2026mechanics}
Seba Contreras, Philipp D{\"o}nges, Laura M{\"u}ller, Piklu Mallick, Sydney Paltra, Ulrik Hvid, Robyn~JN Kettlitz, Andreas Reitenbach, Rodrigo~Amaral Lind, Ma{\'\i}ra Aguiar, et~al.
\newblock Mechanics of pandemics.
\newblock {\em EClinicalMedicine}, 98:104101, 2026.

\bibitem{he2020temporal}
Xi~He, Eric H~Y Lau, Peng Wu, Xilong Deng, Jian Wang, Xinxin Hao, Yiu~Chung Lau, Jessica~Y Wong, Yujuan Guan, Xinghua Tan, et~al.
\newblock {Temporal dynamics in viral shedding and transmissibility of {COVID-19} }.
\newblock {\em Nature Medicine}, 26(5):672--675, 2020.

\bibitem{soni2023performance}
Apurv Soni, Carly Herbert, Honghuang Lin, Yi~Yan, Caitlin Pretz, Pamela Stamegna, Biqi Wang, Taylor Orwig, Colton Wright, Seanan Tarrant, et~al.
\newblock Performance of rapid antigen tests to detect symptomatic and asymptomatic {SARS-CoV-2} infection: a prospective cohort study.
\newblock {\em Annals of internal medicine}, 176(7):975--982, 2023.

\end{thebibliography}

\clearpage

\newpage

%%% Preamble
\renewcommand{\thefigure}{S\arabic{figure}}
\renewcommand{\figurename}{Supplementary~Figure}
\setcounter{figure}{0}
\renewcommand{\thetable}{S\arabic{table}}
\renewcommand{\tablename}{Supplementary~Table}

\setcounter{table}{0}
\renewcommand{\thesection}{S\arabic{section}}
\renewcommand{\thealgocf}{S\arabic{algocf}}
\setcounter{algocf}{0}
\setcounter{section}{0}
\setcounter{page}{1}
\section*{Supplementary Material}

\section{Extended methods}\label{sup_secc:extended}

\subsection{Agent-based epidemic layer and experiments}\label{sup_secc:abm}

Supplementary Table~\ref{tab:gems} lists the parameters of the GEMS epidemic layer. The progression to infectious states follows a susceptible-exposed-infectious-recovered (SEIR) structure. Asymptomatic and pre-symptomatic individuals have the same expected infectious time. Disease-progression timescales follow the default GEMS configuration (Supplementary Table~\ref{tab:models}), with pre-symptomatic infectiousness as observed for SARS-CoV-2 \cite{he2020temporal}. Out-of-household transmission is modulated by the multiplicative seasonal factor
\begin{equation}\label{eq:seasonality}
    \Gamma(t) = \seasAmpl\left(\cos\left(\frac{2\pi}{365}\left(t-\seasPhase\right)\right)+1.25\right),
\end{equation}
where \seasAmpl and \seasPhase represent the amplitude and the phase of the seasonal forcing (i.e., where in the year it peaks), respectively, and the offset of 1.25 keeps community transmission positive year-round. Of the two co-circulating pathogens, the target pathogen has the higher spreading rate, seasonal amplitude, and initial incidence. No cross-reactivity of the test with the test-evasive pathogen is assumed. Default values, inspired by seasonal respiratory infections, are listed in Supplementary Table~\ref{tab:gems} (more details in \url{https://immidd.github.io/GEMS/stable/base-config/}). Infections by the test-evasive pathogen, which add on average 0.9\% to the infections of a season in our simulations, are not counted in the ground-truth incidence $I_w$ of Section~\ref{secc:channel}. Hence, they do not contribute to the observation bias $1-\theta$.

We represent importation by one to five influx events per season ($\nInflux$), at times drawn uniformly within 1 to 24 weeks after the peak of the seasonal forcing. Three agent-based grids are included in the main text. The first varies $\ncohort \in\{100, \,1000, \, 10000,\,100000 \}$ at full compliance under PTP, RTP and MTP ($\propCR=0.25$) for all nine values of $\xi$, from 0.1 to 0.9 in increments of 0.1 (\figref{fig:Figure_2} shows PTP and RTP). The second combines \ncohort (ten log-spaced values from 100 to \num{100000}) with the compliance \pComp (25 log-spaced values from 0.01 to 0.99, and $\pComp=1$) under PTP, for all nine $\xi$. The third combines the same cohort sizes with the random-testing probability \propCR (25 log-spaced values from $1/52$, i.e., once per year on average, to 1) under MTP at full compliance, for $\xi\in\{0.1,0.5,0.9\}$. Every cell comprises ten ground truths with $R=100$ replicates each (\figref{fig:Figure_3}). Variations of the test sensitivity profile and timing, the test intensity and the protocol are discussed in Supplementary Sections~\ref{sup_secc:test_timing} and~\ref{sup_secc:budget}.

\begin{table}[ht!]\caption{\textbf{Parameters of the agent-based epidemic layer and of the simulation ensemble.} Default values of the GEMS simulations of Section~\ref{secc:setting}. Starred symbols refer to the test-evasive pathogen.}
\label{tab:gems}
\centering
\begin{tabular}{lp{8cm}ll}\toprule
Parameter       & Definition   & Default value & Units \\\midrule
$N$             & Population size   & \num{1000000} & people \\
$\nbatches$     & Random populations, each simulated at the nine values of $\xi$        & 10       & - \\
$\nrandom$      & Cohort draws per ground truth and cohort size, shared by all protocols and design values          & 50        & - \\
$R$      & Replicates of the observation per ground truth and design: \nrandom cohort draws, two realizations of the test outcomes each          & 100        & - \\
$t_{\rm sim}$ & Simulation time   & \num{365} & days \\
$\npat$         & Circulating pathogens                                 & 2         & - \\
$\probContact$  & Probability of infection due to contact (general)     & 15\%  & - \\
$\probContact^*$  & $\probContact$ for the test-evasive pathogen     & 10\%  & - \\
$\probHouse$    & Probability of infection due to contact (household)   & 15\%  & - \\
$\probHouse^*$    & $\probHouse$ for the test-evasive pathogen   & 12.5\%  & - \\
$c_r$    & Rate of infection-relevant (close) contacts within each contact setting (household, workplace, school, community); agents participate in several settings   & 1  & per day per setting \\
$\bar{\eta}$    & Mean household size (GEMS builder default)   & 3.5  & people \\
$\init$    & Initial fraction of infection   & 0.5\%  & - \\
$\init^*$    & $\init$ for the test-evasive pathogen    & 0.25\%  & - \\
$\nInflux$ & Importation events per season, each infecting up to 50 susceptible agents for the target pathogen and 25 for the test-evasive one, at times drawn uniformly within 1--24 weeks after the seasonal phase \seasPhase & 1--5 & - \\
$\seasAmpl$     & Seasonal amplitude             & ${\rm Uniform}(0.25,0.50)$  & - \\
$\seasAmpl^*$   & $\seasAmpl$ for the test-evasive pathogen          & ${\rm Uniform}(0.0,0.25)$  & - \\
$\seasPhase$    & Seasonal peak (days from Sept 1st)                     & ${\rm Uniform}(30,90)$  & \SI{}{days} \\
\bottomrule
\end{tabular}%
\end{table}

\subsection{Observation rules}\label{sup_secc:obs_rules}

Tests are assumed to be always available, as cohort studies mail participants a stock of test kits and replenish it on request \cite{rane2026prospective,heise2022Putting}. We write $d=t_{\rm test}-t_{\rm infection}$ for the time of testing relative to infection and $\testAccuracy(d)=P(\mathrm{positive\, test}\mid\mathrm{infected},d)$ for the sensitivity. Inspired by the empirical performance of rapid antigen tests for SARS-CoV-2 \cite{soni2023performance}, we take
\begin{equation}\label{eq:Acc_main}
    \testAccuracy(d) = \begin{cases}
        0, & \textbf{if}\quad d< 2,\\
        0.95, & \textbf{if}\quad 2\leq d\leq 6,\\
        0.95 \cdot \max\{0.0, 1-(d-6)/7\}, & \textbf{if}\quad d> 6,\\
    \end{cases}
\end{equation}
provided $d < t_{\mathrm{recov}}$, the time from infection to recovery, and $\testAccuracy(d) = 0$ otherwise, i.e., individuals no longer test positive once recovered. Under PTP in the agent-based model, each infection has a single detection opportunity, the first scheduled test day after infection ($d=1,\dots,7$ days). The test counts if a scheduled day lies between the onset of infectiousness and recovery, and it then detects the infection with probability $\testAccuracy(d)\,\pComp$. In the implementation, we evaluate this condition for the day after the scheduled day, and the measured $q_{\mathrm{PTP}}$ includes this difference. Scheduled tests take place on Mondays. Under MTP, symptom-triggered tests are evaluated with $\testAccuracy(d)$ at symptom onset, and the random component adds one extra opportunity per infection, offered only if the symptom-triggered test did not detect it. In that case, with probability \propCR, a test is taken on the first scheduled day after infection and succeeds with probability $\testAccuracy(d)\,\pComp$. In the controlled model, every Monday of the detectable window offers a periodic or random test (Supplementary Table~\ref{tab:models}). In the agent-based model, symptom-triggered tests under RTP are assigned a fixed test sensitivity of $0.90$ in place of the profile.

\subsection{Metrics}\label{sup_secc:metrics_si}

For each week $w$, we index the $R$ replicates by the cohort draw $i=1,\dots,\nrandom$ and by the realization $j=1,2$ of the test outcomes of that draw, so that $R=2\,\nrandom$. With $\overline{\hat I}_w^{(i)}$ the mean over the two realizations of draw $i$ and $\overline{\hat I}_w$ the mean over all replicates, we compute
\begin{equation}\label{eq:bias_var}
\begin{aligned}
b_w&=\overline{\hat I}_w-I_w ,
&\mathrm{MSE}_w&=\frac{1}{R}\sum_{i,j}\bigl(\hat I_w^{(i,j)}-I_w\bigr)^{2} ,\\
s_{w,\mathrm{o}}^{2}&=\frac{1}{\nrandom}\sum_{i,j}\bigl(\hat I_w^{(i,j)}-\overline{\hat I}_w^{(i)}\bigr)^{2} ,
&s_{w,\mathrm{d}}^{2}&=\frac{1}{\nrandom-1}\sum_{i}\bigl(\overline{\hat I}_w^{(i)}-\overline{\hat I}_w\bigr)^{2}-\frac{s_{w,\mathrm{o}}^{2}}{2} ,
\end{aligned}
\end{equation}
i.e., the bias $b_w$, the mean squared error, the variance $s_{w,\mathrm{o}}^{2}$ between the test outcomes of one draw, and the variance $s_{w,\mathrm{d}}^{2}$ between cohort draws. The variance of the estimate is their sum, $s_w^{2}=s_{w,\mathrm{d}}^{2}+s_{w,\mathrm{o}}^{2}$. With $R$ replicates, $b_w^{2}$ overestimates the squared bias by the variance of the replicate mean, i.e., by 1 to 2\% of the variance for $R=100$. The three descriptive statistics compare the ground-truth incidence $I_w$ with a single estimate $\hat{I}_w$ over the weeks $w=1,\dots,w_{\mathrm{end}}$, with $w_{\mathrm{end}}$ the last week with nonzero incidence. The Pearson correlation is
\begin{equation}\label{eq:r_pearson}
r_{\rm pearson} = \frac{\sum_{w} (I_w - \bar{I})(\hat{I}_w - \bar{\hat{I}})}{\sqrt{\sum_{w} (I_w - \bar{I})^2 \sum_{w} (\hat{I}_w - \bar{\hat{I}})^2}} ;
\end{equation}
and the seasonal and peak errors are
\begin{equation}\label{eq:e_season}
        e_{\rm season} =\frac{200}{w_{\mathrm{end}}}\sum_{w = 1}^{w_{\mathrm{end}}}\frac{\left|\hat{I}_w-I_w\right|}{I_w +\hat{I}_w + \epsilon},
\qquad
    e_{\rm peak} = 100\,\frac{\left|\hat{I}_{w^{*}}-I_{w^{*}}\right|}{I_{w^{*}}},
\end{equation}
both in percent, with $\epsilon=10^{-8}$ and $w^{*}$ the first week at which $I_w$ is maximal. Because the sums run over the whole simulated year, of which a large part lies outside the epidemic, we also compute season-masked versions of \rcorr and \smape over $\mathcal{S}$. All figures use the season-masked versions, in both models, and the lower bound of Eq.~\ref{eq:floors} is stated for them. The bias, the variance and the RMSE (Eqs.~\ref{eq:bias_var}, \ref{eq:rbias_rrmse} and~\ref{eq:mse_decomposition}) are computed over $\mathcal{S}$ as well.

\subsection{Derivation of the observation results}\label{sup_secc:derivation}

Conditional on the epidemic, $N I_w$ individuals of the population are infected by the target pathogen in week $w$. A cohort of $\ncohort$ participants drawn uniformly without replacement therefore contains $K_w$ of them, with $K_w$ hypergeometric: $\E[K_w]=\ncohort I_w$. Each infected person $j$ has a disease course (day of infection within the week, symptoms, recovery time) that fixes the conditional mean $m_j$ and the conditional variance $v_j$ of the detection weight $X_j$ over the test outcomes, with $\E[m]=\theta$ and $\E[m^2]+\E[v]=\E[X^2]$. Given the cohort, the test outcomes of different persons are independent, so the variance of $\hat I_w=\ncohort^{-1}\sum_{j\in\text{cohort}}X_j$ (Eq.~\ref{eq:estimator}) is the sum of two parts. Within a draw, the test outcomes contribute $\ncohort^{-2}\sum_j v_j$, with expectation $I_w\,\E[v]/\ncohort$. Between draws, $\ncohort^{-1}\sum_j m_j$ is the mean of a sample without replacement from a population in which a fraction $I_w$ carries the values $m_j$ and the rest are zero. Its variance is $(1-f)\,[I_w\E[m^2]-\theta^2I_w^2]/\ncohort$, with $1-f=(N-\ncohort)/(N-1)$ the finite-population correction. Hence
\begin{equation}
\E[\hat I_w] = \E[X]\, I_w \equiv \theta\, I_w,
\qquad
\Var(\hat I_w) =\frac{I_w}{\ncohort}\Bigl\{\E[X^{2}]-f\,\E[m^{2}]-(1-f)\,\theta^{2}I_w\Bigr\},
\label{eq:moments}
\end{equation}
whose form for $I_w\ll1$ and $\ncohort\ll N$ is Eq.~\ref{eq:estimator_moments}, the variance without corrections. The exact form contains two corrections, and both lower the variance. The first, $-f\,\E[m^{2}]$, is the correction for a finite population: the cohort is drawn without replacement, so a person drawn into the cohort cannot be drawn again. It applies to the part of the weight that belongs to the person, whereas the test outcomes are independent of the draw. The second term, $-(1-f)\,\theta^{2}I_w$, corrects for finite incidence, i.e., the binomial term, of relative order $I_w$. Without the corrections, the coefficient of variation of $\hat I_w$ is $(\neff I_w)^{-1/2}$, with \neff as in Eq.~\ref{eq:neff}. The second moment $\E[m^2]$ follows from the variance within a draw, $\E[m^2]=\E[X^2]-\E[v]$. 
Supplementary Table~\ref{tab:variance_forms} compares the two forms with the variance measured in the agent-based model. The measured variance follows the exact form within 1\% for the three protocols and all cohort sizes, and the form without corrections within 4\% for $\ncohort\leq10^{4}$. Averaged over the 90 ground truths, the relative bias over the season deviates from $-(1-\theta)$ by less than 0.15 percentage points at every cohort size (standard error at most 0.32 percentage points, at $\ncohort=10^2$). Conditional on the epidemic, the weekly incidences $I_w$ are fixed, and the correlation between weeks that contagion generates is contained in them. The remaining covariance comes from the cohort draw alone. As we assume that a participant is infected by the target pathogen at most once per season (given the SEIR backbone of the models), a cohort member infected in week $w$ cannot be counted in week $w'\neq w$. The counts of the two weeks are therefore negatively correlated across cohort draws, $\mathrm{Cov}(K_w,K_{w'})=-\ncohort I_wI_{w'}(1-f)$, and
\begin{equation}
\mathrm{Cov}(\hat I_w,\hat I_{w'})=-\frac{\theta^{2}\,I_w I_{w'}\,(1-f)}{\ncohort}.
\label{eq:covariance}
\end{equation}
Relative to the variances, this covariance is of order $\sqrt{I_wI_{w'}}$. We neglect it, i.e., we treat the errors of different weeks as uncorrelated. It does not enter the weekly bias and variance, nor the seasonal sums of the weekly mean squared errors. It would only enter the variance of a season total. The calibrated estimator $\tilde I_w=\hat I_w/\theta$ has mean $I_w$ and variance $\Var(\hat I_w)/\theta^{2}$, and therefore the same coefficient of variation as $\hat I_w$. Since $\E[\sum_{j}X_j^{2}]=\ncohort I_w\,\E[X^{2}]$, the statistic $\hat v_w=\ncohort^{-2}\sum_{j}X_j^{2}$ is an unbiased estimate of $\E[X^{2}]\,I_w/\ncohort$, the variance without corrections. The gamma interval of Fay and Feuer \cite{fay1997confidence} treats $\hat I_w$ as a weighted sum of Poisson counts with mean estimate $y=\hat I_w$ and variance estimate $v=\hat v_w$. Its bounds are $\frac{v}{2y}\,\chi^{2}_{\alpha/2}\bigl(2y^{2}/v\bigr)$ and $\frac{v+w_M^{2}}{2(y+w_M)}\,\chi^{2}_{1-\alpha/2}\bigl(2(y+w_M)^{2}/(v+w_M^{2})\bigr)$, with $\chi^{2}_{q}(k)$ the $q$ quantile of the chi-squared distribution with $k$ degrees of freedom and $w_M$ the largest weight that a single detection can have in $\hat I_w$, i.e., $1/\ncohort$ under PTP and RTP and $1/(\ncohort\propCR)$ under MTP. For the calibrated estimator, both bounds are divided by $\theta$. The mean squared error of the uncalibrated estimator is $\E[(\hat I_w-I_w)^{2}]=(1-\theta)^{2}I_w^{2}+\Var(\hat I_w)$. Summing over the weeks of the season and dividing by $\sum_wI_w^{2}$ yields Eq.~\ref{eq:mse_decomposition}, and equating it for two protocols yields Eq.~\ref{eq:nstar_mse}.

\begin{table}[ht!]
\caption{\textbf{Measured variance of the estimate against two predictions.} Agent-based model, uncalibrated estimator: variance over the 100 replicates, summed over the season weeks, divided by the summed prediction; mean (standard deviation) over the 90 epidemics, so that the standard error of each mean is the standard deviation divided by $\sqrt{90}$. Without corrections: $\E[X^2]I_w/\ncohort$, i.e., Eq.~\ref{eq:moments} for $I_w\ll1$ and $\ncohort\ll N$. Exact form: Eq.~\ref{eq:moments}, with $\E[m^2]$ from the variance within a cohort draw.}
\label{tab:variance_forms}
\centering
\begin{tabular}{llcc}\toprule
Protocol & $\ncohort$ & Without corrections & Exact form (Eq.~\ref{eq:moments}) \\\midrule
PTP & $10^2$ & 0.982 (0.056) & 1.005 (0.058) \\
 & $10^3$ & 0.972 (0.058) & 0.994 (0.056) \\
 & $10^4$ & 0.965 (0.048) & 0.996 (0.048) \\
 & $10^5$ & 0.884 (0.048) & 0.997 (0.052) \\
RTP & $10^2$ & 0.990 (0.066) & 1.004 (0.066) \\
 & $10^3$ & 0.988 (0.050) & 1.002 (0.051) \\
 & $10^4$ & 0.978 (0.054) & 1.001 (0.057) \\
 & $10^5$ & 0.899 (0.044) & 1.001 (0.045) \\
MTP & $10^2$ & 0.987 (0.069) & 0.997 (0.070) \\
 & $10^3$ & 0.990 (0.042) & 1.001 (0.043) \\
 & $10^4$ & 0.985 (0.039) & 1.000 (0.039) \\
 & $10^5$ & 0.946 (0.039) & 0.995 (0.034) \\
\bottomrule
\end{tabular}
\end{table}

If $\theta$ is estimated with a coefficient of variation $\mathrm{CV}(\hat\theta)$, the relative variance of the calibrated estimator becomes approximately $(\neff I_w)^{-1}+\mathrm{CV}(\hat\theta)^{2}$, i.e., it acquires a second component that cohort size does not reduce. This component exceeds the sampling noise once $\neff>1/(\mathrm{CV}(\hat\theta)^{2}I_w)$, e.g., above \num{20000} for $\mathrm{CV}(\hat\theta)=5\%$ at a weekly incidence of 2\%.

The weights by protocol follow from the observation rules of Section~\ref{secc:stressors}. Let $s(d)$ be the test sensitivity $d$ days after infection, zero once the participant has recovered. Under PTP, a participant tests on a fixed weekly schedule and complies with probability $\pComp$, so $X\in\{0,1\}$ and
\begin{equation}
\E[X^{\mathrm{PTP}}]=\E[(X^{\mathrm{PTP}})^{2}]=\pComp\,q_{\mathrm{PTP}},
\qquad q_{\mathrm{PTP}}=\E\!\left[\mathbf{1}\{\text{a scheduled day falls in the infectious window}\}\,s(d)\right],
\end{equation}
where $q_{\mathrm{PTP}}$ is the detection probability at full compliance and $d$ is evaluated at the first scheduled day after infection. Under RTP, a symptomatic participant tests once at symptom onset, so $X\in\{0,1\}$ and $\E[X^{\mathrm{RTP}}]=(1-\xi)\,s_{\mathrm{RTP}}$, with $s_{\mathrm{RTP}}=0.90$ the sensitivity assigned to symptom-triggered tests; the detection fraction of RTP is therefore linear in the asymptomatic fraction. Under MTP at full compliance and with the agent-based rules (below full compliance, $b$ carries a factor \pComp), the symptom-triggered test is tried first and succeeds with probability $a=(1-\xi)\,\E[s(d_{\mathrm{sym}})]$, with $d_{\mathrm{sym}}$ the delay from infection to symptom onset. A random test, taken with probability \propCR and weighted by $1/\propCR$, is offered only if the symptom-triggered test fails:
\begin{equation}
X^{\mathrm{MTP}}=\begin{cases}1 & \text{symptom-triggered component succeeds, probability } a,\\
1/\propCR & \text{symptom-triggered component fails and the random test succeeds, probability } b\,\propCR,\\
0 & \text{otherwise,}\end{cases}
\end{equation}
whence
\begin{equation}
\E[X^{\mathrm{MTP}}]=a+b,\qquad
\E[(X^{\mathrm{MTP}})^{2}]=a+\frac{b}{\propCR}.
\label{eq:mtpmoments}
\end{equation}
Here $b$ is defined by $b\propCR=\Pr(\text{symptom-triggered component fails, and the random test succeeds})$, so that $b=\E[(1-s_y)\,\mathbf{1}\{\text{scheduled day in window}\}\,s(d)]$ with $s_y$ the sensitivity at symptom onset for symptomatic infections and zero otherwise. In the controlled model, both moments of MTP depend on \propCR, and we compute them for each design cell (Supplementary Section~\ref{sup_secc:ctrl_spec}). The three constants $q_{\mathrm{PTP}}$, $a$ and $b$ are properties of the disease and the sensitivity profile alone, and we measure them directly on the agent-based simulations (Section~\ref{secc:results_shape}). The measurement applies the observation rules of Section~\ref{secc:stressors} to every target-pathogen infection of one ground truth per $\xi$ (whether a scheduled day falls in the infectious window, the delay to that day, the delay to symptom onset, and the sensitivity at each) and averages the resulting indicators. Supplementary Table~\ref{tab:constants} lists the measured values.

\begin{table}[ht!]
\caption{\textbf{Measured constants for the agent-based observation layer.} The detection probability of PTP at full compliance ($q_{\mathrm{PTP}}$), the success probability of the symptom-triggered component ($a$) and the random-testing constant ($b$) of MTP, measured across all target-pathogen infections of one ground truth per asymptomatic fraction (about \num{150000} infections each; standard errors in the final digit are at most 1). $P(\mathrm{sym}) = 1-\xi$ within sampling error, while $a/P(\mathrm{sym}) = \E[\testAccuracy(d_{\mathrm{sym}})]$ remains constant. The last row reports the measured large-cohort peak error of MTP at $\xi=0.5$ under three random-testing probabilities, confirming directly that $\E[X^{\mathrm{MTP}}]=a+b$ does not depend on \propCR.}\label{tab:constants}
\centering
\begin{tabular}{lccccc}\toprule
$\xi$ & $q_{\mathrm{PTP}}$ & $a$ & $b$ & $a+b$ & $a/P(\mathrm{sym})$ \\\midrule
0.1 & 0.744 & 0.736 & 0.187 & 0.923 & 0.818 \\
0.3 & 0.743 & 0.573 & 0.310 & 0.883 & 0.817 \\
0.5 & 0.741 & 0.410 & 0.431 & 0.841 & 0.817 \\
0.9 & 0.742 & 0.082 & 0.680 & 0.762 & 0.820 \\
\midrule
\multicolumn{6}{p{0.62\linewidth}}{Relative bias of MTP at $\xi=0.5$ and $\ncohort=10^5$: $-15.9\%$ ($\propCR=0.019$), $-15.8\%$ ($\propCR=0.139$), $-15.8\%$ ($\propCR=1$); peak error: 16.9\%, 15.8\%, 15.9\%.}\\
\bottomrule
\end{tabular}
\end{table}

\subsubsection{Temporal patterns}

Let $\hat I_w=\theta I_w+\varepsilon_w$, with $\E[\varepsilon_w]=0$ and $\Var(\varepsilon_w)=\E[X^{2}]\,I_w/\ncohort$, i.e., Eq.~\ref{eq:moments} without its two corrections. The Pearson correlation between $\hat I$ and $I$ over the season is unaffected by the scale $\theta$, thus
\begin{equation}
r^{2}=\frac{\mathrm{Cov}(\hat I,I)^{2}}{\Var(\hat I)\Var(I)}
=\frac{\theta^{2}\Var(I)^{2}}
{\bigl[\theta^{2}\Var(I)+\tfrac{1}{\ncohort}\E[X^{2}]\,\overline{I}\bigr]\Var(I)},
\end{equation}
and substituting $\E[X^{2}]/(\ncohort\theta^{2})=1/\neff$ yields Eq.~\ref{eq:collapse} with $r_\infty=1$. Since detections are attributed to the week of infection, we use $r_\infty=1$ and compute $\kappa$ from the true curve of each ground truth, so that no constant is fitted (\figref{fig:Figure_3}c).

\subsubsection{Magnitude}
As $\ncohort\to\infty$, the fluctuations vanish and $\hat I_w\to\theta I_w$, so \epeak and the season-masked \smape approach the lower bounds of Eq.~\ref{eq:floors}. Eq.~\ref{eq:floors} assumes $\theta$ constant throughout the season, which is only approximate, since the weekly ratio $\theta_w=\E[\hat I_w]/I_w$ varies by a few percent (Supplementary Section~\ref{sup_secc:weekly}). Exactly, $\epeak=100\lvert1-\theta_{w^{*}}\rvert$ at the peak week $w^{*}$ and $\smape=200\,\overline{\lvert1-\theta_w\rvert/(1+\theta_w)}$, averaged over the season. The bounds computed with the pooled $\theta$ are close to these exact values if all $\theta_w$ lie on one side of unity, and less so if they cross it. This can occur under MTP at full compliance, where $\theta$ approaches and, in some cells, exceeds unity (Supplementary Section~\ref{sup_secc:controlled_maps}). At the baseline of the controlled model, the measured seasonal and peak errors at $\ncohort=10^5$ lie within 0.5 percentage points of the bounds for the three protocols (\figref{fig:Figure_4}c,d).

\subsubsection{The equivalence of two protocols}\label{sup_secc:equivalence}
Without the two corrections of Eq.~\ref{eq:moments}, the seasonal mean squared error of the uncalibrated estimator is $(1-\theta)^2\sum_wI_w^2+\E[X^2]\sum_wI_w/\ncohort$. Equating it for PTP and MTP and solving for \ncohort yields Eq.~\ref{eq:nstar_mse}. A positive root exists only if the differences in the numerator and in the denominator have the same sign. If MTP has both the smaller observation bias and the smaller second moment, its error is smaller at every cohort size; if both are larger, it never is. The curves cross only when one protocol has the smaller observation bias and the other the smaller sampling noise. This is the case in every design cell of both models: MTP has the smaller observation bias and the larger second moment, so a positive root exists in every cell.

\figref{fig:Figure_4}e,f compare Eq.~\ref{eq:nstar_mse} with the crossings measured in the controlled and in the agent-based model. At the baseline of the controlled model, we measure $n^{*}=690$ and predict 693. The star in \figref{fig:Figure_4}a marks this measured crossing, and the dashed lines of the panel are Eq.~\ref{eq:mse_decomposition} with the moments measured from the detection weights. Over the 659 cells of both compliance levels in which the curves cross, the ratio of the measured to the predicted value has a median of 1.00, and all cells agree within 20\%. In the agent-based model, the median ratio of the 680 measured values (one per ground truth and \propCR, for $\xi\in\{0.1,0.5,0.9\}$) is 0.985; 93\% agree within 20\%, and all within a factor of two. The scatter is largest at $\xi=0.9$, where $\theta_M-\theta_P$ is smallest and the denominator of Eq.~\ref{eq:nstar_mse} is least well determined.

The seasonal error is an average of ratios and has no closed form. Its equivalence cohort size and that of the peak error are measured from the crossing of the error curves (Supplementary Section~\ref{sup_secc:ctrl_spec}). Over the $(\xi,\propCR)$ grid at $\pComp=1$, the measured equivalence cohort size for the seasonal error ranges from 309 to \num{83806} (\figref{fig:Figure_4}g). In 92 of the 441 cells at $\pComp=1$ and in 143 at $\pComp=0.5$, MTP already has the smaller seasonal error at the smallest cohort size of the grid ($\ncohort=300$), so the two curves do not cross inside the grid. These cells form the blank region of the map. \figref{fig:Figure_4}h shows the seasonal error at the equivalence point, which ranges from 53.9 to 94.8\% over the cells at $\pComp=1$. It is the target error below which MTP needs the smaller cohort: a lower target requires a cohort above the equivalence cohort size, where MTP has the smaller error.

\subsubsection{Re-dating of detections dated at the test}
With detections dated at the test, an infection contributes its weight $X$ to the week of its first positive test. Let $\tau$ be the mean time from an infection to the middle of the week in which it is reported, in weeks, averaged over the detected infections with their weights. If the daily incidence varies linearly over the range of these delays, then $\E[\hat I_w]=\theta\,[(1-\tau)\,I_w+\tau\,I_{w-1}]$ exactly, i.e., the weekly series is the true one, scaled by $\theta$ and delayed by $\tau$ weeks. Like $\theta$, the delay $\tau$ follows from the observation rules. We compute both by an enumeration over the seven days of infection within the week and over the distributions of the latent period, the delay to symptom onset and the recovery time, with the rules of the controlled model (Supplementary Table~\ref{tab:models}). Substituting this expectation into Eq.~\ref{eq:redate} gives
\begin{equation}
\E[\tilde I_w]=I_w+\tau(1-\tau)\,\bigl(I_{w+1}-2I_w+I_{w-1}\bigr).
\label{eq:redate_mean}
\end{equation}
The estimator is thus unbiased wherever the incidence is linear over three consecutive weeks. Its bias is proportional to the second difference of the weekly incidence, with a coefficient of at most $1/4$, and amounts to $-0.7$ to $-1.0\%$ of the incidence at the peak week at the baseline. The gamma interval is built as above from the detections of the two weeks. A detection of week $w$ enters with the weight $(1-\tau)/(\theta\ncohort)$ and a detection of week $w+1$ with $\tau/(\theta\ncohort)$, each divided by \propCR if it comes from a random test of MTP. The mean estimate $y$ is the sum of these weights, the variance estimate $v$ the sum of their squares, and $w_M$ the largest weight that a single detection can have.

\subsection{Specification of the controlled stochastic model}\label{sup_secc:ctrl_spec}

\subsubsection{Epidemic layer}
The epidemic layer is a daily chain-binomial SEIR process in a population of $N=10^6$ over 420 days, starting on 1~September. The force of infection is $\lambda(t) = (R_0/t_{\rm inf})\,\Gamma(t)\,I(t)/N + \phi_{\rm d}/S(t)$, with $\Gamma(t)=1+0.3\cos(2\pi(t-135)/365)$ peaking in mid-January, $R_0=1.05$ (annual mean), $t_{\rm inf}=7$ days, and a constant importation of $\phi_{\rm d}=\phi/t_{\rm sim}=2000/420$ infections per day. The mean latent period is two days, and the product $R_0\,\Gamma(t)$ varies from 0.74 to 1.37 over the year. With these parameters, the attack rate is 0.34, the peak weekly incidence 0.026 per capita, and the season (Section~\ref{secc:metrics}) lasts 27 or 28 weeks, depending on the realization. Each cohort infection follows the course structure of GEMS with the timescales of Supplementary Table~\ref{tab:models}, drawn independently of the population process. Infectiousness starts $1+\mathrm{Poisson}(2)$ days after infection, symptoms occur with probability $1-\xi$ after a further $\mathrm{Poisson}(1)$ days, and recovery follows $\mathrm{Poisson}(7)$ days after the onset of infectiousness. The asymptomatic fraction $\xi$ affects symptoms only, and the test-evasive pathogen is not included.

\subsubsection{Observation layer}
Supplementary Table~\ref{tab:models} lists the observation rules of the controlled model. A cohort of \ncohort participants is sampled uniformly and fixed for the season. The weeks start on day 0, i.e., 1~September, and the scheduled tests fall on the second day of each week, a Monday. The sensitivity is zero after recovery. The per-infection weights that enter the moments of \figref{fig:Figure_4} are computed with the same routine.

\begin{table}[ht!]
\caption{\textbf{The two models compared.} Where the controlled model differs from the agent-based one, the difference is deliberate: it removes structure so that the epidemic and the cohort can be held fixed across a design grid.}
\label{tab:models}
\centering
\begin{tabular}{p{4.2cm}p{5.6cm}p{5.6cm}}\toprule
 & Agent-based model (GEMS) & Controlled model \\\midrule
Epidemic & Individual-based: households, empirical contacts, seasonal forcing, two pathogens & Chain-binomial SEIR: one pathogen, seasonal forcing, constant importation \\
Seasonal peak & $\mathrm{Uniform}(30,90)$ days after 1 September & Day 135 (mid-January) \\
Latent period & Poisson, mean 1 day & Population: mean 2 days; Individuals: $1+\mathrm{Poisson}(2)$ days \\
Pre-symptomatic/infectious periods & Poisson, means 1 and 7 days (8 if asymptomatic) & Symptom onset: $\mathrm{Poisson}(1)$ days after infectiousness; Recovery: $\mathrm{Poisson}(7)$ days later \\
Sensitivity profile & Eq.~\ref{eq:Acc_main}: zero before day 2, 0.95 to day 6, decays to zero at day 13 & Linear rise to 0.95 at day 2, decays to zero at day 9 \\
Symptom-triggered test & Sensitivity 0.90 (RTP); $\testAccuracy(d_{\rm sym})$ (MTP) & Profile at $d_{\rm sym}$ (RTP, MTP) \\
Periodic opportunities & First scheduled day after infection only & Every Monday within detectable window \\
Mixed protocol: tests offered & Symptom-triggered test plus one random test, taken with probability \propCR on the first scheduled day after infection & Symptom-triggered test plus a random test on each Monday in the detectable window, each with probability \propCR \\
Mixed protocol: order of evaluation & Symptom-triggered test first; the random test only if the first is negative or not done & All candidate tests ordered by time; the earliest positive counts (a random test on the symptom-onset day is evaluated first) \\
Compliance & Scheduled tests only (PTP, MTP) & Every test (scheduled or symptom-triggered) \\
Cohort & $\ncohort$ individuals, drawn without replacement from the $N$ individuals & Drawn once per replicate from an effectively infinite population ($f=0$ in Supplementary Eq.~\ref{eq:moments}) \\
Dating of detections & Week of infection & Week of infection (week of the test only in Supplementary Fig.~\ref{fig:Figure_S4}) \\
Window of all statistics & Season & Season \\
\bottomrule
\end{tabular}
\end{table}

\subsubsection{Seeding and grids}
The epidemic ensemble is generated once, from seeds that depend only on the realization index, and reused across the design grid. Only the importation sweep has its own 8 epidemics for each of its 30 values, generated from the same 8 seeds. Cohort draw $k$ of epidemic realization $e$ is drawn from a seed that depends only on $(e,k)$, independent of the grid position. All random draws that precede the use of a parameter are unconditional and of fixed size, so cohort members are infected at consistent times across cells. Each epidemic realization is observed by 50 cohort draws, with two realizations of the test outcomes per draw. For each cell and each statistic, we store the mean over the $8\times100$ replicates and the standard deviation over the replicates of one epidemic; the standard error of the mean shown in Supplementary Fig.~\ref{fig:Figure_S3} is the standard deviation of the 8 epidemic means divided by $\sqrt{8}$. \figref{fig:Figure_4} uses 60 log-spaced cohort sizes (300 to $10^5$) and a $21\times21$ $(\xi,\propCR)$ grid at $\pComp\in\{1,0.5\}$, with 21 equally spaced values of $\xi$ from 0.1 to 0.9 and 21 log-spaced values of \propCR from $1/52$ to 1. Supplementary Fig.~\ref{fig:Figure_S3} sweeps 30 values of each parameter on the same cohort grid, with the others at the baseline: $\xi=0.5$, $\propCR=0.25$, $\pComp=1$, $s_{\max}=0.95$, and 2000 imported infections per season.

The equivalence cohort size $n^*$ is measured in two ways. For the seasonal error, it is the cohort size at which the mean \smape of MTP first falls below that of PTP, linearly interpolated in $\log_{10}\ncohort$, and likewise for the peak error with the mean \epeak. For the mean squared error (Eq.~\ref{eq:nstar_mse}), it is the cohort size at which the seasonal mean squared error ($\sum_{w\in\mathcal{S}}\mathrm{MSE}_w$) of the uncalibrated MTP estimator first falls below that of PTP, linearly interpolated in $1/\ncohort$. In the controlled model, the curves are first averaged over the 8 epidemic realizations; in the agent-based model, the second definition is evaluated for each ground truth of the third grid. Cells in which the two curves do not cross inside the cohort grid are excluded.

\begin{table}[ht!]
\caption{\textbf{Controlled stochastic model parameters.} Default simulation values for \figref{fig:Figure_4} and parameter ranges (Figs.~\ref{fig:Figure_4},~\ref{fig:Figure_S3}). Shared parameters retain symbols from Tables~\ref{tab:parameters} and~\ref{tab:gems}.}
\label{tab:SI_stoch_params}
\centering
\begin{tabular}{lp{6.4cm}llll}\toprule
Parameter & Definition & Default value & Range explored & Units \\\midrule
\multicolumn{5}{l}{\textit{Epidemic layer}}\\
$N$ & Population size & $10^6$ & - & people \\
$t_{\rm sim}$ & Simulation horizon (day 0 is 1 September) & 420 & - & days \\
$R_0$ & Basic reproduction number, annual mean & 1.05 & - & - \\
$\seasAmpl$ & Relative seasonal amplitude of the forcing $\Gamma(t)=1+\seasAmpl\cos\bigl(2\pi(t-\seasPhase)/365\bigr)$ & 0.3 & - & - \\
$\seasPhase$ & Seasonal peak (days from 1 September) & 135 & - & days \\
$S(0)/N$ & Initial susceptible fraction & 1 & - & - \\
$\phi$ & Imported infections per season, entering at a constant daily rate $\phi/t_{\rm sim}$ & 2000 & 200--10\,000 & per season \\
$\xi$ & Asymptomatic fraction (affects symptoms only) & 0.5 & 0.1--0.9 & - \\
$t_{\rm lat}$ & Mean latent period of the population process; individual courses use $1+\mathrm{Poisson}(2)$ & 2 & - & days \\
$t_{\rm sym}$ & Delay from onset of infectiousness to symptom onset, $\mathrm{Poisson}(t_{\rm sym})$ & 1 & - & days \\
$t_{\rm inf}$ & Mean infectious period; recovery $\mathrm{Poisson}(t_{\rm inf})$ days after onset of infectiousness & 7 & - & days \\
$\eta$ & Test-evasive pathogen & off & - & - \\
\midrule
\multicolumn{5}{l}{\textit{Observation layer}}\\
$\ncohort$ & Cohort size & - & 300--$10^{5}$ (60 log-spaced values) & people \\
$T$ & Testing period (tests fall on Mondays) & 7 & - & days \\
$\pComp$ & Compliance, applied to every scheduled or symptom-triggered test & 1 & 0.5; 0.1--1 & - \\
$\propCR$ & Random-testing probability under MTP & 0.25 & $1/52$--1 & - \\
$s_{\max}$ & Maximum test sensitivity & 0.95 & 0.25--1 & - \\
$t_{\rm peak}$ & Delay from infection to peak sensitivity (linear rise from zero) & 2 & - & days \\
$W_{\rm detection}$ & Detection window: sensitivity falls linearly to zero at $t_{\rm peak}+W_{\rm detection}$ & 7 & - & days \\
\midrule
\multicolumn{5}{l}{\textit{Ensemble and metrics}}\\
$N_E$ & Epidemic realizations & 8 & - & - \\
$N_C$ & Cohort draws per epidemic realization (two realizations of the test outcomes each) & 50 & - & - \\
- & Season mask: weeks with true incidence above this fraction of the peak & 5\% & - & - \\
\midrule
\multicolumn{5}{l}{At the default values: attack rate 0.34, peak weekly incidence 0.026 per capita, season of 27 or 28 weeks.}\\
\bottomrule
\end{tabular}
\end{table}

\clearpage

\section{Supplementary analyses}
\subsection{Test sensitivity profile}\label{sup_secc:test_timing}

In this section, we analyze how test sensitivity $\testAccuracy$, a function of the time elapsed since infection that reflects within-host viral dynamics, affects the observation layer. Here, we relax the profile of the main text and sweep two parameters, with ten values each: the maximum sensitivity $s_{\rm max} \in [0.1,1.0]$ and the detection window $W_{\rm detection} \in [5,50]$ days. The values of $W_{\rm detection}$ are spaced such that the relative sensitivity a week after infection, i.e., $\testAccuracy(7)/s_{\rm max}$, is linear between 0 and 90\%.

Test sensitivity is then given by
\begin{equation}\label{eq:Acc_SI}
    \testAccuracy(d) = \begin{cases}
        s_{\rm max} \cdot \max\{0.0, d/t_{\rm peak}\} & \textbf{if}\quad d < t_{\rm peak},\quad d< t_{\mathrm{recov}}\\
        s_{\rm max} \cdot \max\{0.0, 1-(d-t_{\rm peak})/W_{\rm detection}\} & \textbf{if}\quad t_{\rm peak}\leq d,\quad d< t_{\mathrm{recov}}\\
        0 & \textbf{otherwise,}\\
    \end{cases}
\end{equation}
i.e., sensitivity rises linearly from infection to its maximum at $t_{\rm peak}$, which we keep at 2 days after infection, then decays linearly to zero over the detection window $W_{\rm detection}$, and is zero after recovery.

\begin{figure}[!h]
    \centering
    \includegraphics[width=1.0\linewidth]{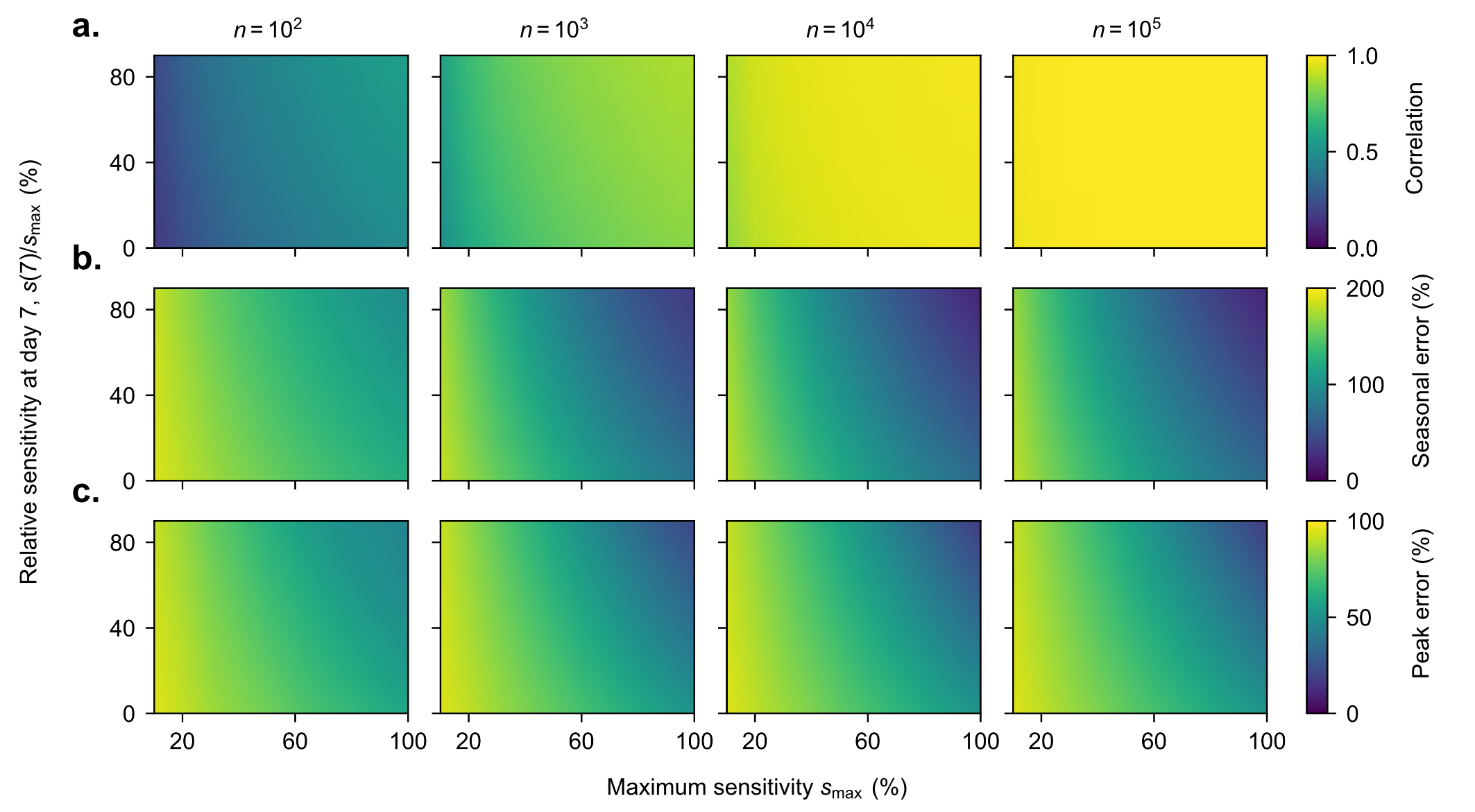}
    \caption{\textbf{Correlation, seasonal error and peak error as functions of the test sensitivity profile under PTP.} Effect of the maximum sensitivity $s_{\rm max}$ (horizontal axis) and the detection window $W_{\rm detection}$ (vertical axis, as the relative sensitivity one week after infection, $\testAccuracy(7)/s_{\rm max}$) on the correlation (\textbf{a}), the seasonal error (\textbf{b}) and the peak error (\textbf{c}), at four cohort sizes. Values are means over $\nbatches=10$ ground truths at $\xi=0.5$, with 100 replicates each.
    }
    \label{fig:Figure_S1}
\end{figure}

The correlation is close to unity when cohort size and maximum sensitivity are both high, and declines rapidly otherwise; because of its strong dependence on cohort size, high sensitivity cannot fully compensate for small cohorts (Supplementary Fig.~\ref{fig:Figure_S1}a). The seasonal and peak errors decrease with either cohort size or maximum sensitivity, and depend more strongly on the latter. A higher sensitivity can offset a small cohort (Supplementary Fig.~\ref{fig:Figure_S1}b,c), which parallels the trade-off between compliance and cohort size of Fig.~\ref{fig:Figure_3}.

Cohort size thus sets the precision of the incidence estimate (its sampling noise) and the sensitivity profile its accuracy (its observation bias). In the terms of Section~\ref{secc:channel}, the profile enters $q_{\mathrm{PTP}}$ and thereby both moments: it lowers \neff, which a larger cohort can compensate for, and $\theta$, which it cannot. The correlation, invariant to the scale $\theta$, is affected only by the first effect; the two errors are affected by both.

\clearpage

\subsection{Mean and standard deviation of the metrics against the testing budget}\label{sup_secc:budget}

\begin{figure}[!h]
    \centering
    \includegraphics[width=1.0\linewidth]{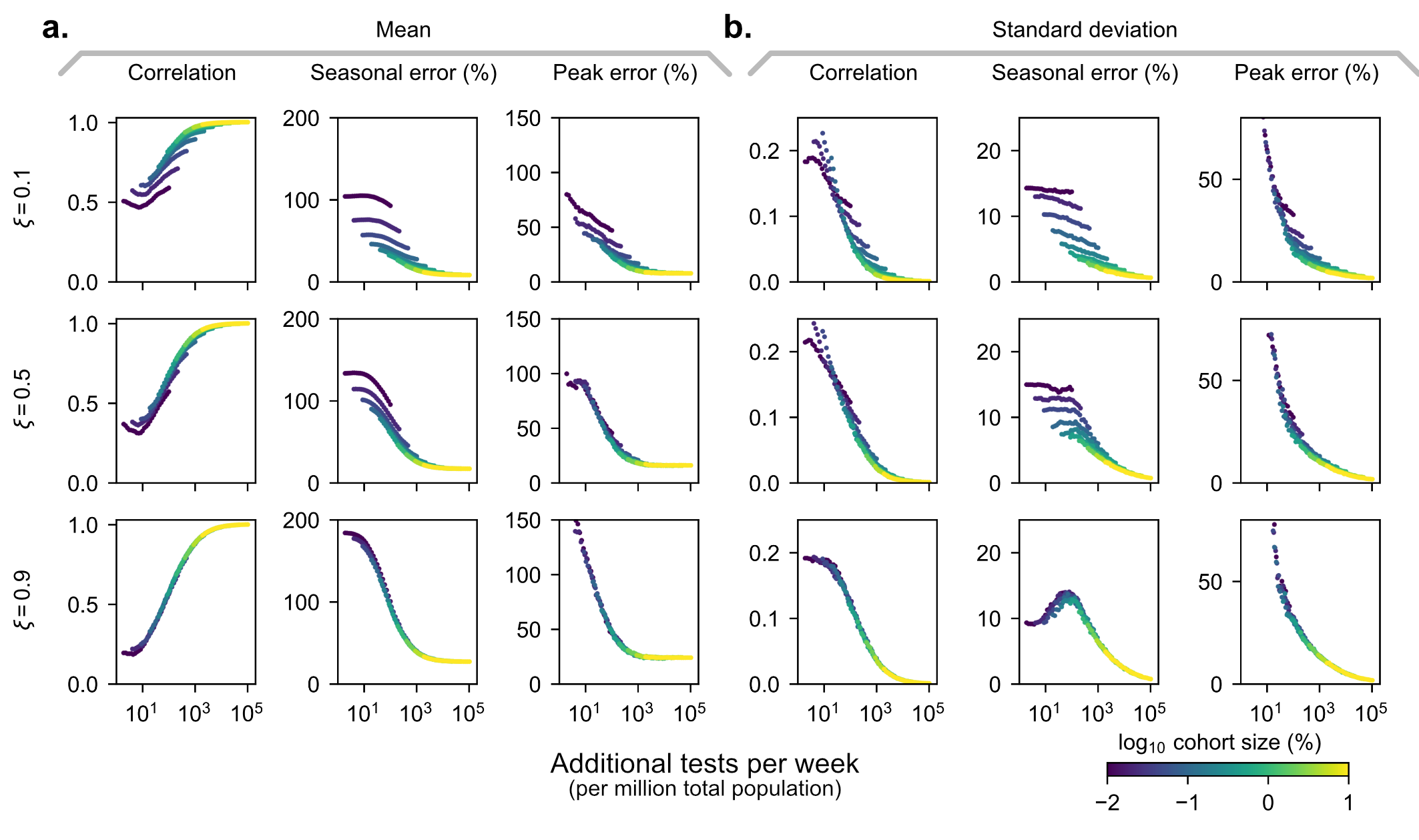}
    \caption{\textbf{Mean and standard deviation of the metrics within testing budgets under the mixed protocol.} Correlation, seasonal error and peak error against the additional tests per week that the random-testing component adds to MTP (per million population), for $\xi = 0.1$, $0.5$ and $0.9$ (\textbf{a.} mean over the ten ground truths per $\xi$, with 100 replicates each; \textbf{b.} standard deviation over the replicates of one ground truth, averaged over the ground truths). The color map is $\log_{10}$ of the cohort size as a percentage of the population; sequential points of one color correspond to increasing \propCR, log-spaced between $\propCR =1/52$ and $\propCR = 1$.
    }
    \label{fig:Figure_S2}
\end{figure}

Supplementary Fig.~\ref{fig:Figure_S2} shows the mean and the standard deviation of the three descriptive statistics under MTP as functions of the additional weekly tests of its random-testing component, $\ncohort\propCR$ per million population. Cohort sizes range from 100 to \num{100000} and \propCR from $1/52$ to 1. These maps follow the predictions of Section~\ref{secc:channel}. The correlation improves with \ncohort because \neff increases too. At low \propCR, however, it initially declines as \propCR increases: the rare detections of the random-testing component carry a weight $1/\propCR$ and increase the second moment of $X$. The seasonal and peak errors decrease to a plateau that does not depend on \propCR, since $\theta=a+b$ does not; the plateau is higher at larger $\xi$ because $a$ decreases with the asymptomatic fraction. The plateau is reached near $\propCR\approx0.5$ for cohorts above about $0.2\%$ of the population, and the standard deviation decreases at the same point (Supplementary Fig.~\ref{fig:Figure_S2}b). At $\xi = 0.5$, reaching $\smape < 50\%$ requires about 200 additional weekly tests per million population, with cohorts of 0.2 to 1\% of the population; cohorts of 100 do not reach it at any \propCR, because their sampling noise remains large even at $\propCR=1$. Along the envelope of these curves, cohort size (a fixed cost) and \propCR (a running cost) are interchangeable through \neff. A surveillance program can therefore identify its scarcest resource (testing capacity, cohort size or budget) on the envelope and obtain the corresponding expected performance.

\clearpage

\subsection{Cohort size against each swept parameter in the controlled model}\label{sup_secc:controlled_maps}

\begin{figure}[!h]
    \centering
    \includegraphics[width=130mm]{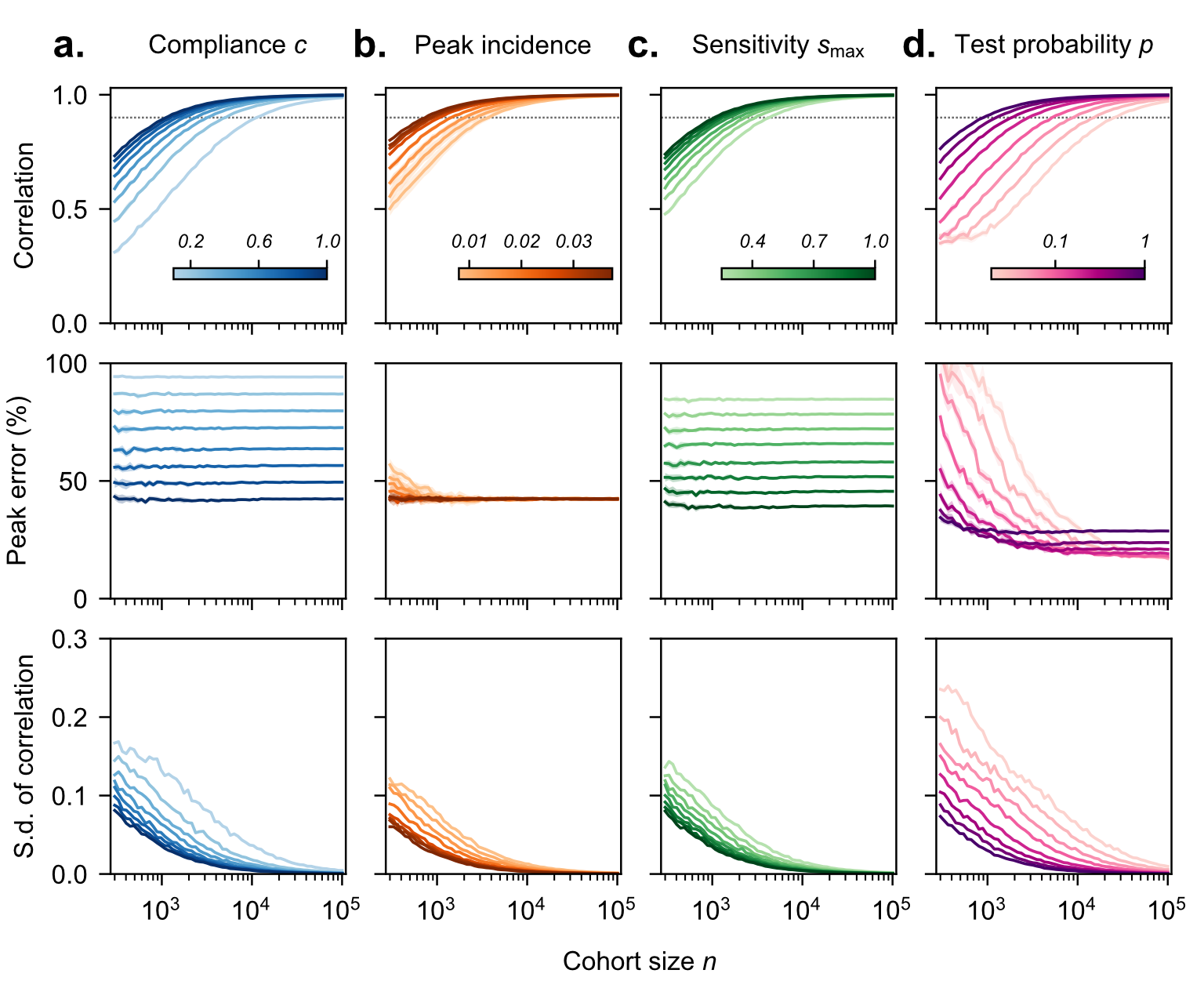}
    \caption{\textbf{Sensitivity analysis of the observation layer in the controlled model.} Columns: compliance $c$ (\textbf{a}), outbreak size (\textbf{b}, set by the importation rate and labeled by the peak weekly per-capita incidence it generates) and maximum test sensitivity $s_{\max}$ (\textbf{c}) under PTP; the random-testing probability $p$ under MTP (\textbf{d}). Rows, from top to bottom: the correlation \rcorr, with the dotted line at 0.9; the peak error \epeak; and the standard deviation of \rcorr across the replicates within an epidemic. Eight of the thirty swept values are shown, shaded from pale to dark as the parameter increases (color keys). Curves are means over 8 epidemic realizations with 100 replicates each; in the first two rows, the bands are $\pm1.96$ standard errors of the mean over the 8 realizations. All other parameters are at the defaults of Supplementary Table~\ref{tab:SI_stoch_params}.
    }
    \label{fig:Figure_S3}
\end{figure}

Supplementary Fig.~\ref{fig:Figure_S3} shows the correlation, the peak error, and standard deviation of the correlation across replicates in the controlled model of Section~\ref{secc:models} against \ncohort. One parameter is varied per column: compliance with testing, outbreak size (set through the importation rate and reported as the peak weekly incidence it yields) and maximum test sensitivity under PTP, and the random-testing probability under MTP. In every column, the curves behave as the derivation predicts. Compliance with testing, test sensitivity and the random-testing probability shift the correlation curves along the cohort-size axis without changing their shape, i.e., Eq.~\ref{eq:collapse} applied to one parameter at a time. They also shift the peak-error plateaus vertically, i.e., the lower bound of Eq.~\ref{eq:floors} changes with $\theta$. In this model, the plateau also shifts with the random-testing probability, because a random test can occur before the symptom-triggered one; the detection then receives the weight $1/\propCR$ and not the unit weight. The weight $1/\propCR$ cancels the probability \propCR that a given Monday test is requested. In this model, however, an infection has several opportunities to be detected (the symptom-triggered test and every Monday of its detectable window), and each contributes its sensitivity times the probability that no earlier test was positive. At small \propCR, earlier random tests are rarely positive, so the detection fraction of MTP increases as \propCR decreases and exceeds one where most infections are symptomatic (up to about 1.03, in 15 cells with $\xi\leq0.14$ and $\propCR<0.14$ at $\pComp=1$). There, the weight is no longer a Horvitz--Thompson weight, and the uncalibrated estimate overestimates the incidence. The relative bias remains $-(1-\theta)$, and calibration removes it. Under the agent-based rules, at most one random test is offered, and only after a negative symptom-triggered test, so that $\theta=a+b\leq1$. Outbreak size, an epidemic-layer parameter, has the opposite effect: it shifts the correlation curves through $\kappa$, the mean-to-variance ratio of the incidence curve, and leaves the peak-error plateau unchanged, since $\theta$ is a property of the observation layer. The sampling noise decreases as $\neff^{-1/2}$ in every column. At the cohort sizes shown, the standard deviation of the correlation over the replicates of one epidemic exceeds the standard deviation of its mean over the 8 epidemics in all but 50 of the 7,200 cells of the four sweeps (Supplementary Section~\ref{sup_secc:ctrl_spec}). These 50 cells belong to one value of the importation sweep.

\clearpage
\subsection{Weekly detection fraction and re-dating}\label{sup_secc:weekly}

In both models, each detection is attributed to the week of infection. The weekly ratio $\theta_w=\E[\hat I_w]/I_w$ then varies little: over the weeks of the season, its root-mean-square relative deviation from $\theta$ is 1.4 to 2.5\% (three protocols, both models). Under PTP and MTP, this variation is systematic. The probability that a scheduled test detects an infection depends on the day of the week of infection, and infections concentrate in the last days of the week while the incidence rises and in its first days while it declines. Calibration by the constant $\theta$ then leaves a weekly bias of opposite sign before and after the peak. The weekly bias is negligible as long as it is small compared with the sampling noise, i.e., as long as
\begin{equation}\label{eq:criterion}
\neff\,I_w\,\bigl(\theta_w/\theta-1\bigr)^{2}\;\ll\;1 .
\end{equation}
For the largest cohorts under PTP, this condition fails, and the confidence interval of the calibrated estimator loses part of its coverage (Fig.~\ref{fig:Figure_3}i). In the controlled model at $\ncohort=10^5$, the relative RMSE then lies 9\% above Eq.~\ref{eq:mse_decomposition}. For the same reason, the lower bounds of Eq.~\ref{eq:floors} become poorer approximations as $\theta$ approaches one (Supplementary Section~\ref{sup_secc:derivation}). The errors of consecutive weeks are weakly and negatively correlated, as Eq.~\ref{eq:covariance} predicts (agent-based model, measured: $-0.007$ to $-0.022$ over the three protocols and four cohort sizes; predicted: $-0.007$ to $-0.017$).

\begin{figure}[!h]
    \centering
    \includegraphics[width=1.0\linewidth]{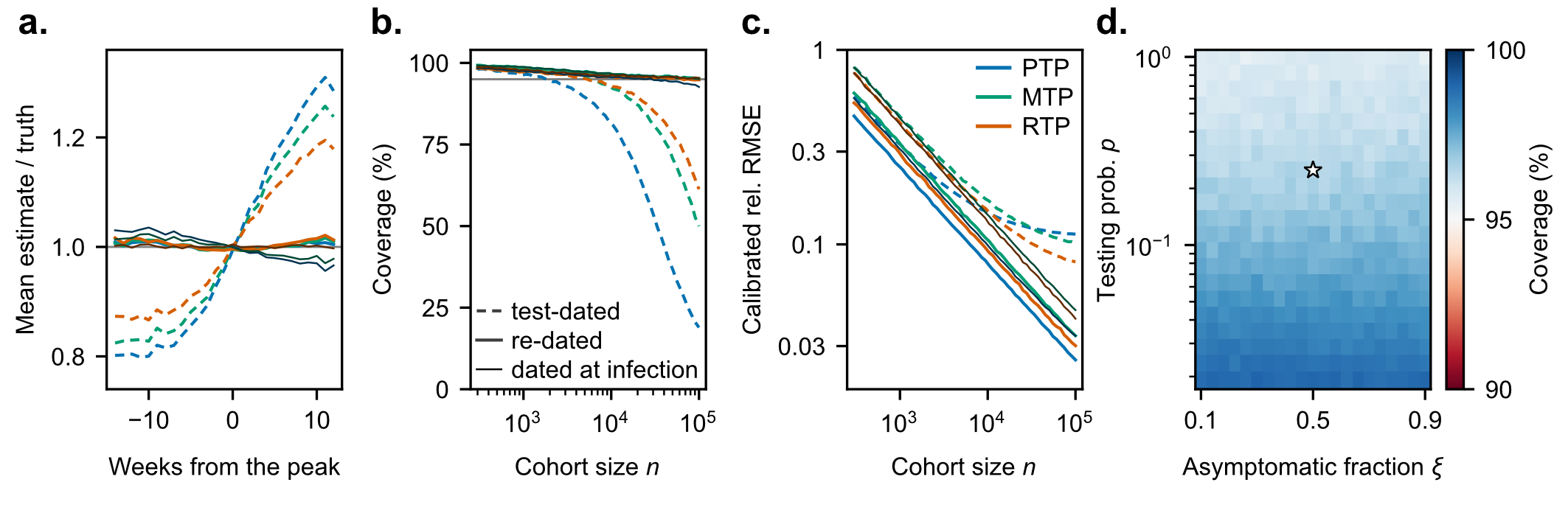}
    \caption{\textbf{Detections dated at the test, and re-dated before calibration, in the controlled model.} Dashed lines: detections dated at the test and calibrated by $\theta$ alone. Thick solid lines: the same detections re-dated before calibration (Eq.~\ref{eq:redate}). Thin solid lines: detections attributed to the week of infection, as in all other figures. Panels (\textbf{a}--\textbf{c}) show the three protocols at the baseline $\xi=0.5$, $\propCR=0.25$, $\pComp=1$, as means over 8 epidemic realizations with 100 replicates each. \textbf{a.}~Ratio of the mean calibrated estimate to the true weekly incidence at $\ncohort=10^5$, against the number of weeks from the peak of each epidemic (weeks of the season common to the 8 epidemics). The horizontal line marks an unbiased estimate. \textbf{b.}~Coverage of the true weekly incidence by the 95\% gamma interval of the calibrated estimator against cohort size. The horizontal line is the nominal level. \textbf{c.}~Relative RMSE of the calibrated estimator against cohort size. \textbf{d.}~Coverage of the re-dated interval under MTP over the $21\times21$ grid in $(\xi,\propCR)$, at $\pComp=1$ and $\ncohort=\num{10387}$. The color scale is centered on the nominal level, and the star marks the baseline.
    }
    \label{fig:Figure_S4}
\end{figure}

A cohort that reports in real time knows the day of the test and not the day of the infection. To show what this changes, we also dated the detections of the controlled model at the test (same runs and same detections; Supplementary Fig.~\ref{fig:Figure_S4}). The estimated curve is then the true one, scaled by $\theta$ and delayed: $\E[\hat I_w]\simeq\theta\,[(1-\tau)\,I_w+\tau\,I_{w-1}]$, where $\tau$ is the mean time, in weeks, from an infection to the middle of the week of its report. At the baseline, $\tau=0.78$, 0.50 and 0.66 weeks under PTP, RTP and MTP (Supplementary Section~\ref{sup_secc:derivation}). Calibration by $\theta$ alone leaves a weekly bias, negative before the peak and positive after it (from about $-20\%$ to $+30\%$ of the weekly incidence under PTP), and the coverage of the interval decreases to 19\% under PTP at $\ncohort=10^5$ (dashed lines in Supplementary Fig.~\ref{fig:Figure_S4}a,b). The remedy is to re-date the detections before calibrating,
\begin{equation}\label{eq:redate}
\tilde I_w=\frac{(1-\tau)\,\hat I_w+\tau\,\hat I_{w+1}}{\theta},
\end{equation}
i.e., to read the calibrated series $\tau$ weeks later by linear interpolation. The re-dated estimator is unbiased up to a term proportional to the curvature of the incidence curve (Eq.~\ref{eq:redate_mean}). Its interval covers the truth in 95 to 99\% of the cases for the three protocols and the 60 cohort sizes (thick solid lines in Supplementary Fig.~\ref{fig:Figure_S4}b), and in at least 94\% in every cell of the $(\xi,\propCR)$ grid of MTP (Supplementary Fig.~\ref{fig:Figure_S4}d). Since the re-dated estimate combines two weeks, its relative RMSE lies below that of the estimate dated at infection (Supplementary Fig.~\ref{fig:Figure_S4}c). Re-dating has one cost: the estimate of week $w$ needs the detections of week $w+1$, so the cohort obtains it one week later. It is this simple only because the delays are short compared with a week: reports two or more weeks after the week of infection carry less than 0.1\% of $\theta$ in every design cell. For longer and more variable delays, the re-assignment requires the distribution of the delay.

\clearpage

\subsection{Cohort size, scheduled tests and cost of the calibrated protocols}\label{sup_secc:effort}

After calibration, the bias terms of Eq.~\ref{eq:mse_decomposition} vanish, and two protocols with the same \neff estimate the incidence with the same relative precision. We write $\nu=\neff/\ncohort=\E[X]^{2}/\E[X^{2}]$ for the effective cohort size per participant. At full compliance, $\nu_{P}=q_{\mathrm{PTP}}$ under PTP, $\nu_{R}=(1-\xi)\,s_{\mathrm{RTP}}$ under RTP, and $\nu_{M}=(a+b)^{2}/(a+b/\propCR)$ under MTP (Section~\ref{secc:channel}). Each week, PTP schedules one test per participant, MTP \propCR tests per participant on average, and RTP none. At equal precision, MTP therefore needs
\begin{equation}\label{eq:effort_ratios}
\frac{\ncohort_{M}}{\ncohort_{P}}=\frac{\nu_{P}}{\nu_{M}},
\qquad
\frac{\propCR\,\ncohort_{M}}{\ncohort_{P}}=\frac{\propCR\,\nu_{P}}{\nu_{M}}=\frac{q_{\mathrm{PTP}}\,(a\propCR+b)}{(a+b)^{2}}
\end{equation}
times the participants and the scheduled tests of PTP. The second ratio increases with \propCR up to $q_{\mathrm{PTP}}/(a+b)$ at $\propCR=1$. Since $a+b>q_{\mathrm{PTP}}$ at all nine values of $\xi$ (measured $\theta$ of MTP between 0.76 and 0.92), MTP needs fewer scheduled tests at every \propCR. The first ratio exceeds one only for $\propCR<b/[(a+b)^{2}/q_{\mathrm{PTP}}-a]$, i.e., for $\propCR<0.46$, 0.79 and 0.97 at $\xi=0.1$, 0.5 and 0.9. At $\xi=0.5$ and $\propCR=0.25$, MTP needs 2.24 times the participants and 0.56 times the scheduled tests of PTP (\figref{fig:Figure_4}i,j).

The symbols of \figref{fig:Figure_4}i,j are computed from the measured \neff of the calibrated estimator, i.e., $\sum_{w}I_w/\sum_{w}\Var(\tilde I_w)$ over the season. They are medians over $\ncohort\leq10^{4}$ in the agent-based model, since at $\ncohort=10^{5}$ the finite-population correction of Eq.~\ref{eq:moments} lowers the variance between cohort draws, and over the 60 cohort sizes in the controlled model. Panel j shows every second value of \propCR. The cohort ratio computed from the measured \neff agrees with Eq.~\ref{eq:effort_ratios} within 9\% in the agent-based model ($\xi\in\{0.1,0.5,0.9\}$ and 25 values of \propCR, within 3\% at $\xi=0.5$). In the controlled model, where the $\theta$ of MTP depends on \propCR (Supplementary Section~\ref{sup_secc:controlled_maps}) and its moments are therefore measured for each \propCR, the agreement is within 1.9\%. In the agent-based model at $\xi=0.9$ and \propCR near one, both protocols need about as many scheduled tests (0.97 predicted, 1.01 measured).

Whether this exchange of tests for participants lowers the cost depends on the ratio $\rho =\gamma_{n}/(|\mathcal{S}|\,\gamma_{t})$. Here, $\gamma_{n}$ is the cost of one participant for one season (recruitment, digital infrastructure, retention), $\gamma_{t}$ that of one test, and $|\mathcal{S}|$ the number of weeks of the season. Per unit of \neff, the costs of the two protocols are proportional to
\begin{equation}\label{eq:cost}
C_{P}=\frac{\rho +1}{\nu_{P}},
\qquad
C_{M}=\frac{\rho +\omega+\propCR}{\nu_{M}},
\end{equation}
with $\omega$ the symptom-triggered tests per participant and week (see below). The cost of MTP is lowest at
\begin{equation}\label{eq:pstar}
\propCR^{*}=\min\Bigl\{1,\sqrt{b\,(\rho +\omega)/a}\Bigr\},
\end{equation}
where, for $\propCR^{*}<1$, $C_{M}=(\sqrt{a(\rho +\omega)}+\sqrt{b})^{2}/(a+b)^{2}$. For $\omega=0$, the Cauchy--Schwarz inequality, $(\sqrt{a}\sqrt{\rho}+\sqrt{b})^{2}\leq(a+b)(\rho +1)$, bounds this cost by $(\rho +1)/(a+b)$, which also holds at $\propCR^{*}=1$. MTP at $\propCR^{*}$ thus has a lower cost than PTP for every $\rho$ whenever $a+b>q_{\mathrm{PTP}}$. Under the agent-based rules, this condition holds by construction, since MTP at $\propCR=1$ is PTP with an additional symptom-triggered test. At $\xi=0.5$, $\propCR^{*}=0.23$, 0.46 and 1 for $\rho =0.05$, 0.2 and 1, with $C_{M}/C_{P}=0.64$, 0.78 and 0.88. The same holds in the controlled model, with the moments of MTP measured at each \propCR. There, MTP at the best \propCR of the grid has the lower cost in every cell of both $(\xi,\propCR)$ grids, for $\rho$ from $10^{-3}$ to $10^{2}$ ($C_{M}/C_{P}\leq0.96$, symptom-triggered tests included).

Symptom-triggered tests do not depend on \propCR, so they enter the cost of MTP as an addition $\omega$ to $\rho$ (Eqs.~\ref{eq:cost} and~\ref{eq:pstar}). The stored tables contain no count of tests, and we obtain $\omega$ from the detections. RTP detects a fraction $s_{\mathrm{RTP}}=0.90$ of the symptomatic infections by the target pathogen, and the test-evasive pathogen adds 0.9\% (0.2 to 2.4\%) to the infections of a season (Supplementary Section~\ref{sup_secc:abm}). In the agent-based model, a participant thus takes 0.20 symptom-triggered tests per season at $\xi=0.5$ (0.36 at $\xi=0.1$, 0.04 at $\xi=0.9$), i.e., $\omega=0.010$ per week of the season (20 weeks on average). With them, at $\xi=0.5$ and $\rho =0.05$, $\propCR^{*}$ rises from 0.23 to 0.25 and $C_{M}/C_{P}$ from 0.64 to 0.66 (\figref{fig:Figure_4}k). The bound above becomes $(\rho +\omega+1)/(a+b)$, which remains below $C_{P}$ for every $\rho$ if $\omega<(a+b-q_{\mathrm{PTP}})/q_{\mathrm{PTP}}$, i.e., if a participant takes fewer than 4.8, 2.7 and 0.54 symptom-triggered tests per season of 20 weeks at $\xi=0.1$, 0.5 and 0.9. The simulated infections satisfy this condition. Symptomatic episodes caused by infections that our models do not contain would increase $\omega$.

Two further results bound what MTP offers. First, after calibration, RTP is more precise per participant than MTP at $\propCR=0.25$ for $\xi\leq0.7$ (at $\xi=0.5$, $\nu_{R}=0.45$ against $\nu_{M}=0.33$, measured 0.45 and 0.34), because the $1/\propCR$ weights cost precision. Second, what MTP offers over RTP is the robustness of its calibration. The detection fraction changes by $-0.90$ per unit of $\xi$ under RTP, by $-0.20$ under MTP, and not at all under PTP (linear fits of the measured $\theta$ over the nine values of $\xi$). If $\xi$ is misjudged by 0.1 at $\xi=0.5$, the calibrated estimate is biased by $-17\%$ or $+25\%$ under RTP, by $\pm2.4\%$ under MTP, and by less than 0.1\% under PTP (\figref{fig:Figure_4}l). In this panel, the lines are $\theta(0.5)/\theta(0.5+\delta)-1$ for an error $\delta$ in the assumed $\xi$, with the $\theta$ measured at the nine values of $\xi$ and interpolated linearly between them. The symbols come from the simulations at $\xi=0.5$: the mean uncalibrated estimate, summed over the season, is divided by the $\theta$ measured at $\xi=0.5+\delta$ and compared with the true season total (for $\delta=\pm0.1$ and $\pm0.2$, as the mean over the replicates, the ten ground truths and the four cohort sizes).

%TC:endignore

\end{document}